\documentclass[a4paper,11pt]{article}
\pdfoutput=1 %

\usepackage{jheppub} 
\usepackage{amsmath,amssymb,graphicx,float,slashed,xcolor,multicol}
\usepackage{tabularx}
\usepackage{url}
\usepackage{footmisc}
\usepackage{amsfonts}
\usepackage{cancel}
\usepackage{color}
\usepackage{multirow} 
\usepackage{pifont}
\usepackage{epstopdf}
\usepackage{comment}
\usepackage{microtype}
\usepackage{booktabs} 
\usepackage{natbib}
\usepackage{array}
\usepackage{mathrsfs}
\usepackage[toc,page]{appendix}
\usepackage{mathtools}
\usepackage{romannum}
\usepackage{enumitem}
\usepackage{multirow}
\usepackage{cleveref}
\usepackage{caption,subcaption}
\usepackage{float}
\usepackage{multirow}
\usepackage{upgreek}
\usepackage[toc,page]{appendix}
\usepackage{romannum}
\usepackage{threeparttable}
\usepackage{xspace}				
\usepackage{tikz}
\usetikzlibrary{arrows,shapes}
\usetikzlibrary{trees}
\usetikzlibrary{matrix} 
\usetikzlibrary{positioning}				
\usetikzlibrary{calc,through}				
\usetikzlibrary{decorations.pathreplacing}  
\usepackage{pgffor}							
\usetikzlibrary{decorations.pathmorphing}	
\usetikzlibrary{decorations.markings}
\makeatletter
\gdef\@fpheader{}
\makeatother

\tikzstyle{block} = [draw, rectangle, 
minimum height=3em, minimum width=6em]

\colorlet{modelrevision}{black}
\DeclareRobustCommand{\modelchange}[1]{\textcolor{modelrevision}{#1}}

\newcommand*{\rom}[1]{\expandafter\@slowromancap\romannumeral #1@}

\newcommand{\GeV}{\mathrm{GeV}}

\def\beq{\begin{equation}}
\def\eeq{\end{equation}}
\def\bea{\begin{eqnarray}}
\def\eea{\end{eqnarray}}

\title{More Natural Heavy Axion from Enlarged Color}

\author[a]{Giacomo Cacciapaglia,}
\author[b,c]{Vigilante di Risi,}
\author[b,c]{Xu-Hui Jiang,}
\author[b,c]{Dan Lin,}
\author[b,c]{Teng Ma}

\affiliation[a]{Laboratoire de Physique Th\'eorique et Hautes \'Energies (LPTHE), UMR 7589, Sorbonne Universit\'e \& CNRS, 4 place Jussieu, 75252 Paris Cedex 05, France}
\affiliation[b]{International Centre for Theoretical Physics Asia-Pacific (ICTP-AP), University of Chinese Academy
of Sciences (UCAS), 100190 Beijing, China} 
\affiliation[c]{Taiji Laboratory for Gravitational Wave Universe (Beijing), University of Chinese Academy of Sciences (UCAS), Beijing 100049, China}

\emailAdd{cacciapa@lpthe.jussieu.fr,
dirisi.vigilante1998@ucas.ac.cn,
jiangxuhui@ucas.ac.cn,
lindan24@mails.ucas.ac.cn,
mateng@ucas.ac.cn}

\abstract{Enlarged-color models can raise the axion mass through additional confining dynamics and alleviate the axion quality problem. However, raising the confinement scale to enhance the axion mass also increases Higgs fine-tuning through the shared Yukawa couplings of quarks and their confining partners. We propose an enlarged-color framework with two axions in which fermion mixing suppresses the hypercolor (HC) Yukawa couplings while preserving the Standard Model (SM) quark Yukawas. Compared with traditional enlarged-color models, this suppression can reduce the associated Higgs tuning by up to eight orders of magnitude while preserving the confinement-induced axion mass. HC confinement and small instantons at high scales can make both axions much heavier than the QCD axion at the same decay constant. Gauge symmetries protect the tree-level alignment of the QCD, HC and small-instanton potentials, allowing the two axions to relax all strong CP angles to zero. A conservative power-counting estimate of radiative misalignment gives a residual strong CP angle well below the experimental bound. At large HC confinement scales, the accompanying pseudo-Nambu-Goldstone bosons also evade collider bounds through large masses or suppressed couplings to SM particles.
}

\begin{document}
\maketitle
\raggedbottom

\section{Introduction}

Quantum Chromodynamics (QCD) admits a CP-violating vacuum angle $\bar\theta_{\rm QCD}$, which sums the phase of the coefficient of the gluon topological term with the phase of the quark mass determinant~\cite{Callan:1976je,Jackiw:1976pf,tHooft:1976rip,tHooft:1976snw}. The neutron electric dipole moment bound requires $|\bar\theta_{\rm QCD}|\lesssim10^{-10}$~\cite{Crewther:1979pi,Abel:2020NeutronEDM,Pospelov:2000ThetaEDM}. The two independent contributions, which can be expected to be of order unity, must therefore cancel to a better than one part in $10^{10}$. The absence of an explanation for this cancellation within the Standard Model (SM) is the strong CP problem.

The Peccei--Quinn (PQ) mechanism addresses this problem by rendering the vacuum angle dynamical~\cite{Peccei:1977hh,Peccei:1977ur}. Spontaneous breaking of an anomalous global $U(1)_{\rm PQ}$ produces a light pseudo-scalar field, the axion, whose QCD-induced potential is minimized at vanishing physical vacuum angle~\cite{Weinberg:1977ma,Wilczek:1977pj}. The conventional KSVZ~\cite{Kim:1979if,Shifman:1979if} and DFSZ~\cite{Zhitnitsky:1980tq,Dine:1981rt} models allow the axion decay constant $f_a$ to lie far above the electroweak scale. QCD dynamics generates the axion potential, whose curvature determines the mass through the vacuum susceptibility $\chi_{\rm QCD} = m_a^2f_a^2\simeq(75\,\mathrm{MeV})^4$, so a large decay constant implies a light axion~\cite{GrilliDiCortona:2015jxo,DiLuzio:2020wdo,Sannino:2026wgx}.

This solution requires a highly accurate PQ symmetry, protected against explicit breaking terms. In fact, higher-dimensional PQ-breaking operators with independent phases, such as those generated by quantum gravity, compete with the small QCD potential, displace its minimum and reintroduce an unacceptable strong CP angle. This is the axion quality problem~\cite{Kamionkowski:1992mf,Holman:1992us,Barr:1992qq,Ghigna:1992iv,Dine:2022Quality}. One approach to soften this problem relies on gauge symmetries to suppress the allowed PQ-breaking operators~\cite{Holman:1992us,Randall:1992ut,Lillard:2018fdt,Ardu:2020qmo,Vecchi:2021shj,Gherghetta:2025fip}. Another approach strengthens the axion potential through additional strong gauge dynamics~\cite{Dimopoulos:1979HeavyAxion,Tye:1981HeavyAxion,Holdom:1982Raising,Holdom:1985vx}. At fixed $f_a$, the larger curvature gives a heavier axion and reduces the vacuum shift caused by a given PQ-breaking contribution~\cite{Rubakov:1997HeavyAxion,Fukuda:2015VisibleAxion,Hook:2020HighQuality}. The additional potential, however, must also preserve the CP-conserving minimum. Typically, raising the axion mass requires severe fine-tuning in the scalar sector, hence weakening the solution of the strong CP problem with an axion into a relocation of fine-tuning~\cite{Cacciapaglia:2026mirror,Valenti:2022tsc}.

Mirror symmetry provides one way to align the additional potential with QCD. In mirror models, a common axion couples both to QCD and to a mirror color sector, whose CP phases are related by the symmetry~\cite{Rubakov:1997HeavyAxion,Berezhiani:2001MirrorAxion,Fukuda:2015VisibleAxion}. Raising the mirror Higgs vacuum expectation value increases the mirror quark thresholds and the mirror confinement scale, strengthening the axion potential~\cite{Berezhiani:2001MirrorAxion,Fukuda:2015VisibleAxion,Dunsky:2024MirrorAxion}. The resulting hierarchy between the two electroweak scales, however, generically requires fine-tuning of the scalar potential~\cite{Berezhiani:2001MirrorAxion,Fukuda:2015VisibleAxion}. Asymmetric spontaneous breaking of the mirror $Z_2$ offers a mechanism to address this issue~\cite{Cacciapaglia:2026mirror}. In the asymmetric vacuum, the visible gauge symmetry is broken while its mirror counterpart remains unbroken. The mirror gauge interaction then confines and dynamically generates the additional scale, avoiding a tuned mirror Higgs vacuum expectation value. Confining mirror grand unified theories (GUTs) provide one realization of this mechanism.

The additional gauge dynamics can also arise from embedding QCD in a larger color gauge group~\cite{Dimopoulos:1979HeavyAxion}. Breaking this group leaves an extra confining sector that enhances the axion potential~\cite{Gherghetta:2016EnlargedColor,Gaillard:2018ColorUnified,Valenti:2022tsc}. Product color groups can also generate independent potentials for several axions through short-distance instantons~\cite{Agrawal:2017ksf}. Small-instanton contributions depend on ultraviolet thresholds and the interactions that saturate the fermion zero modes~\cite{Holdom:1982Raising,Holdom:1985vx,Flynn:1987SmallInstantons,Csaki:2019instanton,Kitano:2021fdl,Kivel:2022Supersizing,Csaki:2023ziz,Sesma:2025Functional}. Chiral selection rules can suppress these contributions~\cite{Aoki:2024SmallInstantons}, while additional CP-odd interactions can shift their minima~\cite{Bedi:2022EnhancedEDMs}. Heavy axions have also been connected to composite Higgs dynamics~\cite{Gherghetta:2020CompositeAxion,Gupta:2021SmallInstantons,Goertz:2026Emergent}.\footnote{Further realizations include heavy axions from asymptotically safe QCD~\cite{Kobakhidze:2016rwh}, five-dimensional small instantons~\cite{Gherghetta:2020FiveD} and strong dynamics with collider signatures~\cite{Dimopoulos:2016lvn}. Related strong CP solutions use anomalous chiral symmetries and massless ultraviolet quarks~\cite{Hsu:2004mf,Hook:2014cda,Bedi:2025MasslessGrandColor}.}

Enlarged-color models, however, introduce additional fine tuning in the Higgs potential via the new confinement scale, the same as raising the axion potential. In fact, SM quarks share a common enlarged-color multiplet with confining partners, with whom they also share Yukawa couplings to the SM Higgs field~\cite{Valenti:2022tsc}. The partner of the top, therefore, couples strongly to the Higgs, inducing sizeable mixing between the composite electroweak doublets formed at confinement and the elementary Higgs. Integrating out the composite doublets generates a Higgs mass correction proportional to the square of the confinement scale. Raising this scale to enhance the axion mass therefore increases the fine-tuning required to reproduce the measured Higgs mass and electroweak scale. More generally, decoupling the Higgs-coupled partners with explicit masses introduces new mass matrices. Their independent CP phases misalign the QCD and new-sector axion potentials and spoil the strong CP solution, as discussed in~\cite{Gherghetta:2016EnlargedColor,Valenti:2022tsc}.

In this work, we propose a mechanism that suppresses Higgs mixing while preserving the alignment of the axion potentials. The Higgs correction is dominated by the top-partner Yukawa coupling, while the hypercolor (HC) confinement-induced axion potential is controlled by the smallest up- and down-type Yukawa products. Mixing the singlet partners with additional fermions reduces their overlap with the original Higgs-coupled fields, suppressing their effective Yukawas while preserving the physical SM quark Yukawas. This mixing allows the top-partner Yukawa coupling to be reduced with little change in the confinement contribution to the axion potential until the third-generation up- and down-type Yukawa product falls below that of the lightest generation. Compared with conventional enlarged-color models with unsuppressed partner Yukawas, this mechanism can reduce Higgs mixing tuning by up to $10^8$ at fixed confinement-induced axion mass.

We realize this mechanism in a model based on the enlarged-color gauge symmetry  $SU(3+2k)\times Sp(2k)$, spontaneously broken to $SU(3)_c\times Sp(2k)_{HC}$. Two axions are introduced to dynamically cancel the CP vacuum phases of the SU and Sp gauge groups, respectively.
In addition to the potential generated by the $Sp(2k)_{HC}$ confinement, small instantons of the extra $Sp(2k)$ gauge group generate an independent axion potential. In contrast to small-instanton models in which SM quark zero modes require light-quark Yukawa insertions~\cite{Agrawal:2017ksf,Csaki:2019instanton}, the zero modes here are saturated by vectorlike fermion masses. This potential therefore carries no light-quark Yukawa suppression and can be sizable. Together with the confinement contribution retained by the mixing mechanism, it can make both axions heavy.

The paper is organized as follows. Section~\ref{sec:model} introduces the fields, symmetries and fermion mixing, and establishes the mass-phase alignment. Section~\ref{sec:confinement} derives the confinement-induced potential and Goldstone spectrum and explains the reduction in Higgs tuning. Section~\ref{sec:instanton} discusses small instantons and gauge-coupling evolution. Section~\ref{sec:numero} examines the axion spectrum, axion quality, and phenomenological constraints. Section~\ref{sec:loopcorrections} discusses radiative corrections to strong CP alignment. Section~\ref{sec:conclusions} concludes. Appendix~\ref{app:higgs_induced_potential} details the Higgs-induced chiral potential, and Appendix~\ref{app:dashenalignment} derives the HC axion potential and susceptibility through vacuum alignment.

\section{Model and symmetry structure}\label{sec:model}

After the enlarged-color breaking, the iso-singlet quark partners mix with new fermions that have no direct Higgs Yukawa couplings. This mixing can place most of the original Higgs-coupled singlet in a heavy state, leaving a light state that is mostly a new fermion. The light state inherits a Higgs Yukawa coupling only through its small admixture of the original singlet. The colored quarks do not participate in this mixing, so their Higgs Yukawas remain unchanged. In this section, we introduce the fields and symmetries of the model, derive the light-fermion couplings and Higgs mass correction, and explain the alignment mechanism protecting the axion potentials.

\subsection{Gauge structure and field content}

To mix the iso-singlet quark partners with new fermions, we supplement the enlarged-color group $SU(N)$~\cite{Valenti:2022tsc} with a symplectic gauge group $Sp(2k)$. The new fermions form two vectorlike pairs of weak singlets per generation, $(\psi_U,\psi'_D)$ and $(\psi_D,\psi'_U)$. They transform in the fundamental of $Sp(2k)$ and are neutral under $SU(N)$. The vacuum expectation value (VEV) of a bifundamental scalar $\Sigma$ breaks $SU(N)\times Sp(2k)$ to QCD and the diagonal hypercolor group $Sp(2k)_{\rm HC}$. The same VEV generates the mixing between the quark partners and the new fermions. The symmetry breaking is
\begin{equation}
 SU(N)\times Sp(2k)\times U(1)'_Y
 \xrightarrow{\langle\Sigma\rangle}
 SU(3)_c\times Sp(2k)_{\rm HC}\times U(1)_Y~,
 \label{eq:breaking}
\end{equation}
where $N=2k+3$ with $k$ a positive integer. \modelchange{The $SU(2)_L\times U(1)_X$ gauge symmetry remains unbroken. Table~\ref{tab: rep} lists the fields and their charges.} We use left-handed Weyl notation for three generations of fermions. The anomaly-free $U(1)_X$ gauges the enlarged-color generalization of baryon minus lepton number ($B-L$), and one right-handed neutrino per generation cancels its cubic and mixed gravitational anomalies. The scalar sector consists of the elementary Higgs doublet $H$ and the bifundamental $\Sigma$. \modelchange{All perturbative gauge anomalies cancel generation by generation. Each generation contains $2k+4$ weak doublets and four Weyl fundamentals of $Sp(2k)$. Both multiplicities are even, so neither group has a mod-two global anomaly~\cite{Witten:1982fp}.}

\begin{table}[htbp]
\centering
\begin{tabular}{cccccc}
\toprule
Field & $SU(N)$ & $Sp(2k)$ & $SU(2)_L$ & $U(1)_Y^\prime$ & $U(1)_X$ \\
\midrule
$\Psi_u$ & $\overline{N}$ & $1$ & $1$ & $-\frac{1}{2}-\frac{1}{2N}$ & $-1/N$ \\
$\Psi_d$ & $\overline{N}$ & $1$ & $1$ & $\frac{1}{2}-\frac{1}{2N}$  & $-1/N$ \\
$\Psi_Q$ & $N$ & $1$ & $2$ & $\frac{1}{2N}$ & $1/N$ \\
\addlinespace[4pt]
$L$ & $1$ & $1$ & $2$ & $-\frac{1}{2}$ & $-1$ \\
$e_R^c$ & $1$ & $1$ & $1$ & $1$ & $1$ \\
$\nu_R^c$ & $1$ & $1$ & $1$ & $0$ & $1$ \\
\addlinespace[4pt]
$\psi_U/\psi'_U$ & $1$ & $2k$ & $1$ & $-\frac{1}{2}$ & $\pm1/N$ \\
$\psi_D/\psi'_D$ & $1$ & $2k$ & $1$ & $\frac{1}{2}$ & $\pm1/N$ \\
\addlinespace[4pt]
$\Sigma$ & $N$ & $2k$ & $1$ & $\frac{1}{2N}$ & $0$ \\
$H$ & $1$ & $1$ & $2$ & $\frac{1}{2}$ & $0$ \\
\bottomrule
\end{tabular}
\caption{\modelchange{Gauge representations and Abelian charges of the fields.} Each fermion occurs in three generations. \modelchange{The upper and lower signs of the $U(1)_X$ charges refer to the unprimed and primed singlets, respectively. The axions are neutral under $U(1)_X$.}}
\label{tab: rep}
\end{table}

The $SU(N)$ and $Sp(2k)$ gauge groups admit independent topological terms. We introduce one axion for each group,
\begin{equation}
 \mathcal L_\theta = \sum_{i=1}^{2}\left(\theta_i+\frac{a_i}{f_{ai}}\right)\frac{g_i^2}{32\pi^2}
 G_i^{A\mu\nu}\widetilde G^A_{i\mu\nu}~,
 \label{eq:theta}
\end{equation}
where $i=1,2$ label $SU(N)$ and $Sp(2k)$, respectively. For each group, $G_i$ is the field strength, $g_i$ the gauge coupling and $\theta_i$ the vacuum angle. The dual field strength is defined as $\widetilde G^{\mu\nu}=\epsilon^{\mu\nu\rho\sigma}G_{\rho\sigma}/2$, and $f_{ai}$ denotes the decay constant of the axion $a_i$.

The Higgs Yukawa interactions of the $SU(N)$ multiplets have the same structures as in the SM,
\begin{equation}
 -\mathcal L_Y = Y_u\Psi_Q H\Psi_u+Y_d\Psi_Q\widetilde H\Psi_d+\mathrm{h.c.}~,
 \label{eq: PsiHPsi}
\end{equation}
where $Y_u$ and $Y_d$ are dimensionless $3\times3$ flavor matrices and $\widetilde H=i\sigma_2 H^*$. Here, flavor indices and invariant gauge and Lorentz contractions are left implicit, for simplicity. The SM quarks and their HC partners belong to the same $SU(N)$ multiplets and hence share the same Yukawa couplings to $H$. The $U(1)_X$ charges allow the unprimed singlets to couple to the $SU(N)$ multiplets through $\Sigma$ via
\begin{equation}
 -\mathcal L_\Sigma = Y_{\Sigma u}\Psi_u\Sigma\psi_D+Y_{\Sigma d}\Psi_d\Sigma\psi_U+\mathrm{h.c.}~,
 \label{eq:SigmaY}
\end{equation}
where $Y_{\Sigma u}$ and $Y_{\Sigma d}$ are dimensionless $3\times3$ flavor matrices. \modelchange{The gauge symmetries also allow the mass terms}
\begin{equation}
 \modelchange{-\mathcal L_M=M_{UD}(\psi_U\psi'_D+\psi_D\psi'_U)+\mathrm{h.c.}~,}
 \label{eq:mixing}
\end{equation}
\modelchange{where we have chosen a common $3\times3$ mass matrix $M_{UD}$ for the two bilinears. In general, the gauge symmetries allow independent mass matrices for these terms. The $U(1)_X$ charges forbid the mass terms $\psi_U\psi_D$ and $\psi'_U\psi'_D$ as well as Yukawa couplings of the primed singlets to $\Sigma$. Since no weak doublet transforms under $Sp(2k)$, the new singlets admit no direct renormalizable Yukawa coupling to $H$.}

We take the bifundamental VEV to be
\begin{equation}
 \langle\Sigma\rangle=v_\Sigma
 \begin{pmatrix}0_{3\times 2k}\\ \mathbf 1_{2k}\end{pmatrix}~,
 \label{eq:SigmaVEV}
\end{equation}
where the upper block preserves $SU(3)_c$ and the lower block preserves $Sp(2k)_{\rm HC}$, the diagonal subgroup of $Sp(2k)\subset SU(N)$ and the second gauge factor. \modelchange{The VEV also preserves $SU(2)_L\times U(1)_X$.} The unbroken hypercharge generator is
\begin{equation}
 Y=Y'+\operatorname{diag}\!\left(
 \frac{k}{3N}\mathbf 1_3,-\frac{1}{2N}\mathbf 1_{2k}\right)~,
 \label{eq:hypercharge}
\end{equation}
which reproduces the SM hypercharges. The traceless diagonal $SU(N)$ generator enters with the opposite sign in the antifundamental representation. Under the unbroken group, the $SU(N)$ multiplets decompose as
\begin{equation}
 \Psi_u=(u_R^c,U_R^c)^T~,\qquad
 \Psi_d=(d_R^c,D_R^c)^T~,\qquad
 \Psi_Q=(q_L,Q_L)^T~,
\end{equation}
where $u_R^c$ and $d_R^c$ are the SM quark singlets and $q_L$ is the SM quark doublet. Their partners $U_R^c$, $D_R^c$ and $Q_L$ are fundamentals of $Sp(2k)_{\rm HC}$ with $SU(2)_L\times U(1)_Y$ quantum numbers
\begin{equation}
 U_R^c:(\boldsymbol1,-\tfrac12)~,\qquad
 D_R^c:(\boldsymbol1,+\tfrac12)~,\qquad
 Q_L:(\boldsymbol2,0)~.
\end{equation}
The interactions in Eq.~\eqref{eq:SigmaY} generate masses for the iso-singlet HC components without affecting the colored quarks. \modelchange{Since all new fermions are weak singlets, $Q_L$ remains unmixed before electroweak symmetry breaking.} The light singlet in the up sector is a linear combination of $U_R^c$ and $\psi'_U$, while its down-sector counterpart is a linear combination of $D_R^c$ and $\psi'_D$.

\subsection{Light hyperfermions and their Higgs interactions}
\label{sec: lighttcf}
We identify the light fermion states after symmetry breaking and derive how their mixing suppresses the singlet partners' Higgs couplings. To make this mechanism explicit, we first consider a single generation with real, positive mixing parameters. We write $H^0=(v_{\rm EW}+h)/\sqrt{2}$, where $v_{\rm EW}$ is the elementary Higgs VEV, and $m_r=y_rv_{\rm EW}/\sqrt{2}$ for $r=u,d$, where $y_r$ is the corresponding Higgs Yukawa eigenvalue. \modelchange{The HC fermion mass terms then take the form}
\begin{equation}
 \modelchange{\begin{aligned}
 -\mathcal L_{\rm mass}={}&
 \begin{pmatrix}Q_L^u&\psi_D\end{pmatrix}
 \begin{pmatrix}m_u&0\\ Y_{\Sigma u}v_\Sigma&M_{UD}\end{pmatrix}
 \begin{pmatrix}U_R^c\\ \psi'_U\end{pmatrix}\\[4pt]
 &+\begin{pmatrix}Q_L^d&\psi_U\end{pmatrix}
 \begin{pmatrix}m_d&0\\ Y_{\Sigma d}v_\Sigma&M_{UD}\end{pmatrix}
 \begin{pmatrix}D_R^c\\ \psi'_D\end{pmatrix}
 +\mathrm{h.c.}~,
 \end{aligned}}
 \label{eq:fullmass}
\end{equation}
\modelchange{where $Q_L^u$ and $Q_L^d$ denote the upper and lower components of $Q_L=(Q_L^u,Q_L^d)^T$, respectively.}

For three generations, each entry of the mass matrices in
Eq.~\eqref{eq:fullmass} becomes a $3\times3$ flavor block. With the index convention of Eq.~\eqref{eq:SigmaY}, the lower-left block in sector $r=u,d$ is $v_\Sigma Y_{\Sigma r}^T$.
\modelchange{We neglect electroweak symmetry breaking when diagonalizing these matrices, since the heavy singlet masses are well above the electroweak scale.} For real diagonal matrices $Y_{\Sigma u}$, $Y_{\Sigma d}$ and \modelchange{$M_{UD}$}, the light HC singlets are
\begin{equation}
 \begin{aligned}
 \chi_{u,i}&=s_{u,i}U_{R,i}^c-c_{u,i}\psi'_{U,i}~,\\
 \chi_{d,i}&=s_{d,i}D_{R,i}^c-c_{d,i}\psi'_{D,i}~,
 \end{aligned}
 \label{eq:conf-lightmodes}
\end{equation}
where $i=1,2,3$ labels the generations. We denote the diagonal entries of $Y_{\Sigma r}$ and $M_{UD}$ by $Y_{\Sigma r,i}$ and $M_{UD,i}$, respectively. The coefficients $s_{r,i}$ and $c_{r,i}$ are the sine and cosine of the corresponding mixing angles, with
\begin{equation}
 s_{u,i}=
 \frac{M_{UD,i}}{\sqrt{Y_{\Sigma u,i}^2v_\Sigma^2+M_{UD,i}^2}}~,
 \qquad
 s_{d,i}=
 \frac{M_{UD,i}}{\sqrt{Y_{\Sigma d,i}^2v_\Sigma^2+M_{UD,i}^2}}~.
 \label{eq:flavoroverlaps}
\end{equation}

The combinations orthogonal to the light singlets in Eq.~\eqref{eq:conf-lightmodes} are
\begin{equation}
 \begin{aligned}
 \chi_{u,i}^H&=c_{u,i}U_{R,i}^c+s_{u,i}\psi'_{U,i}~,\\
 \chi_{d,i}^H&=c_{d,i}D_{R,i}^c+s_{d,i}\psi'_{D,i}~.
 \end{aligned}
 \label{eq: heavyhcfermion}
\end{equation}
\modelchange{The heavy combinations $\chi_{u,i}^H$ and $\chi_{d,i}^H$ pair with $\psi_{D,i}$ and $\psi_{U,i}$, respectively. The resulting singlet masses are}
\begin{equation}
 \modelchange{M_{S_u,i}=\sqrt{Y_{\Sigma u,i}^2v_\Sigma^2+M_{UD,i}^2}~,\qquad
 M_{S_d,i}=\sqrt{Y_{\Sigma d,i}^2v_\Sigma^2+M_{UD,i}^2}~,}
 \label{eq:heavymasses}
\end{equation}
which are assumed to lie well above the HC
confinement scale. Below these mass thresholds, each generation contains the light weak doublet $Q_{L,i}$ and two light weak singlets $\chi_{u,i}$ and $\chi_{d,i}$. The doublet contributes two Weyl fundamentals of $Sp(2k)_{\rm HC}$ and each singlet contributes one, giving four per generation and twelve in total, equivalent to six Dirac flavors of $Sp(2k)_{\rm HC}$.

For $r=u,d$, Eqs.~\eqref{eq:conf-lightmodes} and~\eqref{eq:flavoroverlaps} show that the light singlet $\chi_{r,i}$ is predominantly a primed fermion when $M_{UD,i}\ll Y_{\Sigma r,i}v_\Sigma$. In the opposite limit, the original HC singlet dominates. The Higgs interactions of the surviving hyperfermions therefore depend on their overlaps with $U_R^c$ and $D_R^c$ and take the form
\begin{equation}
 -\mathcal L_{\rm light}
 =\lambda_u Q_L H\chi_u
 +\lambda_d Q_L\widetilde H\chi_d
 +\mathrm{h.c.}~,
 \label{eq:lightL}
\end{equation}
with the effective HC Yukawa matrices
\begin{equation}
 \lambda_u=Y_uS_u~,\qquad
 \lambda_d=Y_dS_d~.
 \label{eq:flavormatching}
\end{equation}
Here, $S_u$ and $S_d$ describe the flavor overlaps of the original HC singlets with the light eigenstates. For the real diagonal matrices $Y_{\Sigma u}$, $Y_{\Sigma d}$ and \modelchange{$M_{UD}$} considered above, each generation mixes independently, giving
$S_r=\operatorname{diag}(s_{r,1},s_{r,2},s_{r,3})$. Interestingly, the flavor-dependent singlet mixing allows us to suppress selected HC Yukawa couplings relative to their SM counterparts. This suppression plays an important role in controlling the mixing between the elementary Higgs and the composite doublets after HC confinement, as we will discuss in Sec.~\ref{sec:higgsmixing}.

\subsection{Higgs mixing and fine-tuning}\label{sec:higgsmixing}

The confinement of the hypercolor $Sp(2k)_{HC}$ binds the light hyperfermions and produces a spectrum of pseudo-Nambu--Goldstone bosons (pNGBs), including composite electroweak doublets. We denote one such doublet by $H_C$, with fermion content
\[
 Q_L\chi_d\sim H_C~,
 \qquad Q_L\chi_u\sim i\sigma_2H_C^*~.
\]
Gauge and Lorentz contractions and normalization factors are implicit. The Yukawa interactions in Eq.~\eqref{eq:lightL} mix $H_C$ with the elementary Higgs. Around an electroweak-preserving HC vacuum, their quadratic potential is
\begin{equation}
 V^{(2)}=m_H^2H^\dagger H+m_C^2H_C^\dagger H_C
 +(\mu_{HC}^2 H^\dagger H_C+\mathrm{h.c.})~,
 \label{eq:doubletpotential}
\end{equation}
with $m_C^2>0$. The mixing coefficient scales as $\mu_{HC}^2\sim\lambda_r B_0 f$, where $f$ is the HC Goldstone decay constant and $B_0=-\langle\bar\chi\chi\rangle_{m\to0}/f^2>0$ is a nonperturbative low-energy constant.

For suppressed HC Yukawas and negligible $g_X$ corrections, electroweak gauge interactions explicitly break the HC flavor symmetry and generate the pNGB doublet mass,
\[
 m_C^2\simeq C_g(3g^2+g_Y^2)f^2~.
\]
Here $g$ and $g_Y$ are the electroweak gauge couplings, and $C_g$ includes the gauge-loop factor and nonperturbative HC matching, as defined in Eq.~\eqref{eq:conf-gaugepotential}. Gauge vacuum alignment in the vectorlike HC theory favors a condensate that preserves $SU(2)_L\times U(1)_Y$~\cite{Peskin:1980gc,Preskill:1981Alignment}. The gauge contribution therefore raises the energy of doublet fluctuations, giving $C_g>0$~\cite{Witten:1983Inequalities}.

The composite doublet adjusts to the elementary Higgs background. Its zero-momentum equation of motion gives $H_C=-(\mu_{HC}^2)^*H/m_C^2$. Substituting this into the potential produces a negative correction to the coefficient of $H^\dagger H$,
\begin{equation}
 \delta m_H^2\big|_{\rm mix}=-\frac{|\mu_{HC}^2|^2}{m_C^2}~.
 \label{eq:Hthreshold}
\end{equation}
A correction much larger than $m_h^2/2$ must be canceled by the original Higgs mass parameter to reproduce the measured Higgs mass $m_h$. We quantify this tuning by
\begin{equation}\label{eq: deltamix}
 \Delta_{\rm mix}=\frac{2|\delta m_H^2|_{\rm mix}}{m_h^2}
 =\frac{2|\mu_{HC}^2|^2}{m_C^2m_h^2}~.
\end{equation}
A value $\Delta_{\rm mix}\gg1$ corresponds to a cancellation at the level of $1/\Delta_{\rm mix}$.

When one quark partner dominates the Higgs mass correction, its Yukawa coupling controls the tuning. Combining Eq.~\eqref{eq:flavormatching} with $B_0\propto f$ and $m_C^2\propto f^2$ then gives
\[
 \Delta_{\rm mix}\propto\frac{|y_r|^2f^2}{m_h^2}s_r^2~.
\]
At fixed $f$ and strong matching coefficients, a smaller singlet overlap $s_r$ suppresses the partner Yukawa coupling and hence reduces the elementary–composite Higgs mixing and the associated tuning, while leaving the SM quark Yukawa unchanged.

We work in the weak-mixing regime $|\mu_{HC}^2|\ll m_C^2$, where the induced composite VEV and Higgs kinetic correction are small. The full flavor dependence and the tuning at fixed axion mass are discussed in Sec.~\ref{subsec:conf-tuning}.

\subsection{Axion potentials and strong CP alignment}\label{sec:phases}

The axion potential receives contributions from QCD confinement, HC confinement and $Sp(2k)$ small instantons. To preserve the strong CP solution, the partner mixing must leave these contributions with a common CP-conserving minimum.

Before removing the fermion mass phases, QCD inherits the angle $\theta_1+a_1/f_{a1}$. A unit HC instanton carries unit topological charge in both ultraviolet gauge factors, so the corresponding HC angle is $\theta_1+\theta_2+a_1/f_{a1}+a_2/f_{a2}$.

Removing mass phases by chiral fermion rephasings shifts the topological angles through the anomaly~\cite{Fujikawa:1979ay}. In our left-handed Weyl convention, the removed mass phase is subtracted from the angle. For QCD, the quark mass determinant contributes $\arg\det(Y_uY_d)$. The same rephasings act on the quarks' HC partners, giving an equal shift of the HC angle.

\modelchange{We next remove the phase of $\det M_{UD}$ from both mass terms in Eq.~\eqref{eq:mixing} by rephasing $\psi'_U$ and $\psi'_D$. Since both primed fields are $SU(N)$ singlets, these rotations leave the QCD angle unchanged. Each rotation shifts the $Sp(2k)$ angle by $-\arg\det M_{UD}$, giving a total shift of $-2\arg\det M_{UD}$. The HC angle receives the same shift after symmetry breaking.}

\modelchange{The block-triangular form of the mass matrices in Eq.~\eqref{eq:fullmass} ensures that $Y_{\Sigma u}$ and $Y_{\Sigma d}$ drop out of the full HC mass phase.}\footnote{\modelchange{For a real Higgs VEV and nonsingular mass matrices, the phase of the Pfaffian of the full antisymmetric HC mass matrix is $\arg\det(Y_uY_d)+2\arg\det M_{UD}$, up to a field-ordering sign. Each primed singlet pairs through $M_{UD}$, leaving the original HC fields to pair through the Higgs Yukawa couplings. This factorization holds for general flavor matrices.}} Combining the inherited gauge angles with these mass-phase shifts gives
\begin{equation}
\begin{aligned}
 \bar\theta_{\rm QCD}&=\theta_1+\frac{a_1}{f_{a1}}-\arg\det(Y_uY_d)~,\\
 \bar\theta_{\rm SI}&=\theta_2+\frac{a_2}{f_{a2}}-\modelchange{2\arg\det M_{UD}}~,\\
 \bar\theta_{\rm HC}&=\bar\theta_{\rm QCD}+\bar\theta_{\rm SI}~.
 \label{eq:phasealignment}
\end{aligned}
\end{equation}
Here $\bar\theta_{\rm QCD}$, $\bar\theta_{\rm HC}$ and $\bar\theta_{\rm SI}$ are the physical vacuum angles of $SU(3)_c$, $Sp(2k)_{\rm HC}$ and $Sp(2k)$, respectively.

The axion potential therefore takes the form
\begin{equation}
 V=V_{\rm QCD}(\bar\theta_{\rm QCD})+V_{\rm HC}(\bar\theta_{\rm QCD}+\bar\theta_{\rm SI})+V_{\rm SI}(\bar\theta_{\rm SI})~.\label{eq:alignedpotential}
\end{equation}
The small-instanton potential $V_{\rm SI}=-\chi_{\rm SI}\cos\bar\theta_{\rm SI}$, with $\chi_{\rm SI}>0$, is minimized at $\bar\theta_{\rm SI}=0$. QCD and HC likewise favor vanishing physical vacuum angles, with the latter result derived in Sec.~\ref{subsec:conf-susceptibility}. Two axions therefore suffice to minimize all three potentials, as setting $\bar\theta_{\rm QCD}=\bar\theta_{\rm SI}=0$ automatically gives $\bar\theta_{\rm HC}=0$. This common minimum solves strong CP at tree level. Radiative shifts are examined in Sec.~\ref{sec:loopcorrections}.

\section{Confinement and Higgs tuning}\label{sec:confinement}

The light hyperfermions introduced in Sec.~\ref{sec:model} condense at the HC confinement scale and give rise to a spectrum of Goldstone bosons. The HC dynamics generates an additional axion potential, while the Yukawa interactions of the light hyperfermions induce mixing between the elementary Higgs and the composite doublets. In this section, we determine the HC confinement scale, evaluate the Goldstone spectrum and the corresponding axion potential, and examine how the fermion mixing in our model reduces the Higgs mixing and so does the Higgs tuning.

\subsection{Gauge-coupling evolution and HC confinement}
\label{subsec:conf-rge}

The HC confinement scale depends on the renormalization group (RG) evolution of the gauge couplings. We define $\alpha_i=g_i^2/(4\pi)$, where $g_1$, $g_2$, $g_s$ and $g_{\rm HC}$ denote the gauge couplings of $SU(2k+3)$, $Sp(2k)$, $SU(3)_c$ and $Sp(2k)_{\rm HC}$, respectively. After the symmetry breaking in Sec.~\ref{sec:model}, QCD inherits the $SU(N)$ coupling, while the diagonal HC gauge field receives kinetic contributions from both parent groups. The tree-level matching conditions are therefore
\begin{equation}
 \alpha_s(v_\Sigma)=\alpha_1(v_\Sigma)~,\qquad
 \alpha_{\rm HC}^{-1}(v_\Sigma)=\alpha_1^{-1}(v_\Sigma)+\alpha_2^{-1}(v_\Sigma)~.
 \label{eq:si-gaugematch}
\end{equation}

At one-loop order, the gauge couplings evolve according to
\begin{equation}
 \frac{d\alpha_i^{-1}}{d\ln\mu}=\frac{b_i}{2\pi}~.
 \label{eq:conf-beta}
\end{equation}
We assume that the remaining components of $\Sigma$ and the heavy hyperfermions decouple around the symmetry-breaking scale $v_\Sigma$. Below these thresholds, only twelve light Weyl fundamentals remain in the HC sector, and the corresponding one-loop coefficient is $b_{\rm HC}=(11k-1)/3$.

\begin{figure}[htbp]
    \centering
    \includegraphics[width=0.8\linewidth]{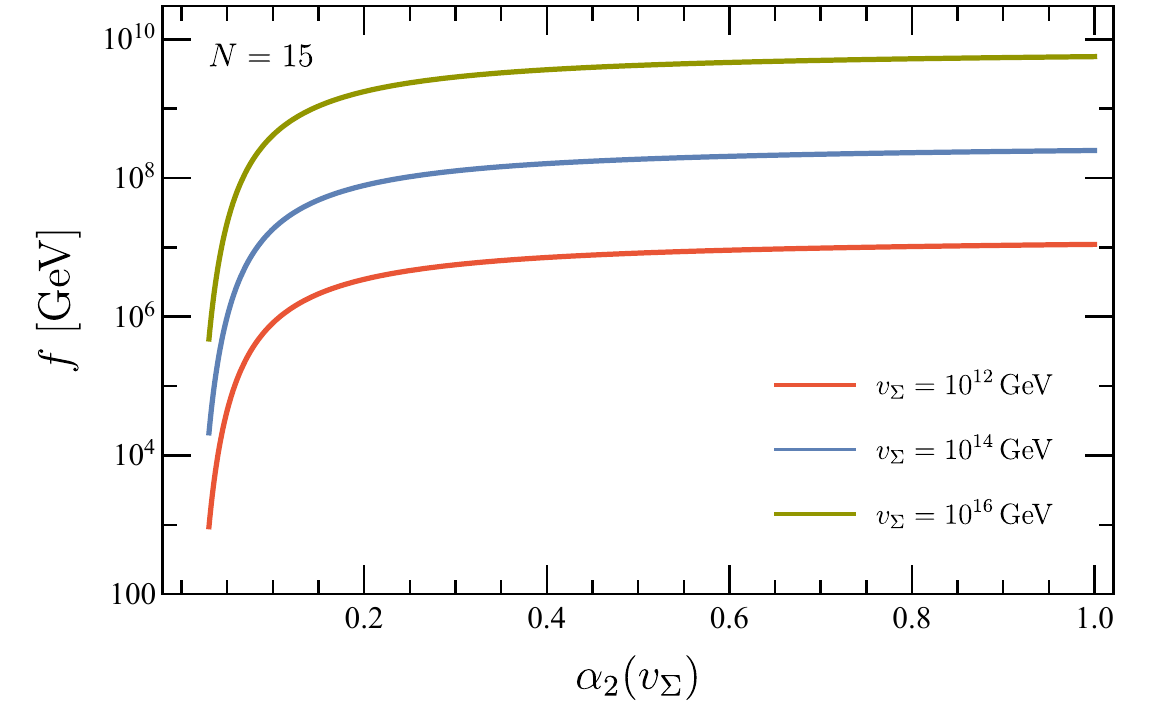}
    \caption{Goldstone decay constant $f$ as a function of the gauge coupling $\alpha_2(v_\Sigma)$ for $N=15$. The three curves in red, blue, and green correspond to the symmetry-breaking scales $v_\Sigma=10^{12},\,10^{14},\,10^{16}\,\GeV$, respectively.}
    \label{fig:f_alpha2}
\end{figure}

Following the large-$N$ scaling adopted in Ref.~\cite{Valenti:2022tsc}, we identify the HC confinement scale with $\Lambda_{\rm HC}=4\pi f/\sqrt{N}$, where $f$ denotes the Goldstone decay constant. The matching conditions in Eq.~\eqref{eq:si-gaugematch} and the RG evolution then determine the confinement scale as
\begin{equation}
 \Lambda_{\rm HC}\simeq v_\Sigma\exp\!\left[-\frac{2\pi}{b_{\rm HC}}\left(\frac{1}{\alpha_s(v_\Sigma)}+\frac{1}{\alpha_2(v_\Sigma)}\right)\right]~,
 \label{eq:si-alphaf}
\end{equation}
where the QCD gauge coupling evolves according to
\begin{equation}
 \frac{1}{\alpha_s(v_\Sigma)}=\frac{1}{\alpha_s(m_t)}+\frac{7}{2\pi}\ln\!\left(\frac{v_\Sigma}{m_t}\right)~,
 \label{eq:conf-qcd-running}
\end{equation}
with $\alpha_s(m_t)=0.108$ at $m_t=173\,\mathrm{GeV}$. For a given symmetry-breaking scale $v_\Sigma$, the HC confinement scale is thus determined by the $Sp(2k)$ gauge coupling $\alpha_2(v_\Sigma)$, which also governs the small instanton contribution discussed in Sec.~\ref{sec:instanton}. For illustration, we take $N=15$ and present the dependence of $f$ on $\alpha_2(v_\Sigma)$ in Fig.~\ref{fig:f_alpha2} for three representative symmetry-breaking scales, $v_\Sigma=10^{12},\,10^{14},\,10^{16}\,\mathrm{GeV}$. At fixed $v_\Sigma$, a larger $\alpha_2(v_\Sigma)$ strengthens the HC gauge coupling at the matching scale, such that confinement occurs at a higher energy scale. Similarly, at fixed $\alpha_2(v_\Sigma)$, a higher symmetry breaking scale increases $f$, although this dependence is partially compensated by the RG evolution of the QCD gauge coupling in Eq.~\eqref{eq:conf-qcd-running}. At confinement, the light hyperfermions condense and spontaneously break their global flavor symmetry. The resulting Goldstone spectrum is discussed in the following subsection.

\subsection{Chiral symmetry breaking and the Goldstone spectrum}
\label{subsec:conf-goldstones}

The light hyperfermions possess a global $SU(12)$ flavor symmetry, while HC confinement spontaneously breaks it as \cite{KOSOWER1984215}
\begin{equation}\label{eq:conf-coset}
 SU(12)\longrightarrow Sp(12)~,
\end{equation}
giving rise to 65 Goldstone bosons. We parameterize these fields through an antisymmetric unitary matrix $\Pi$~\cite{Galloway:2010bp}, which transforms as $\Pi\to g\Pi g^T$ under $g\in SU(12)$. Around a reference vacuum $\Pi_0$, we have
\begin{equation}
 \Pi=\exp\!\left(\frac{2i}{f}\sum_{a=1}^{65}\pi_a T^a\right)\Pi_0~,
\end{equation}
where the broken generators satisfy $\operatorname{Tr}(T^aT^b)=\delta^{ab}$. With this convention the fields $\pi_a$ have canonical normalization in the kinetic term
\begin{equation}
 \mathcal L_{\rm kin}=\frac{f^2}{8}\operatorname{Tr}\!\left[(D_\mu\Pi)^\dagger D^\mu\Pi\right]~.
\end{equation}

We choose $\Pi_0$ to preserve $SU(2)_L\times U(1)_Y$. Before the elementary Higgs acquires a VEV, electroweak-charged pNGBs receive positive squared masses from gauge interactions in the gauge-dominated regime considered here~\cite{Peskin:1980gc,Preskill:1981Alignment}. The HC condensate is therefore stable against vacuum misalignment that would break electroweak symmetry.

In this vacuum, the 65 Goldstone directions decompose under $SU(2)_L\times U(1)_Y$ as
\begin{equation}
 \mathbf{65}\longrightarrow 3\,\mathbf{3}_0
 \oplus 9\left(\mathbf{2}_{1/2}\oplus\mathbf{2}_{-1/2}\right)
 \oplus 3\left(\mathbf{1}_1\oplus\mathbf{1}_{-1}\right)
 \oplus 14\,\mathbf{1}_0~.
\end{equation}

The HC Yukawa couplings in Eq.~\eqref{eq:flavormatching} explicitly break $SU(12)$. We collect $\lambda_u$ and $\lambda_d$ into four antisymmetric spurions $Y_\chi^\alpha$, one for each real component of the elementary Higgs doublet. Their expressions are given in Appendix~\ref{app:higgs_induced_potential}. At second order in the spurions, Higgs exchange generates the Higgs-independent potential
\begin{equation}
\begin{aligned}
 V_Y=\frac{f^4}{N}\sum_{\alpha=1}^4\bigg[
 &-\frac{c_{ud}}{4}\operatorname{Re}\operatorname{Tr}
 (Y_\chi^\alpha\Pi Y_\chi^\alpha\Pi)
 +c_A\big|\operatorname{Tr}(Y_\chi^\alpha\Pi)\big|^2 \\
 &+c_B\operatorname{Re}\!\left[\big(\operatorname{Tr}(Y_\chi^\alpha\Pi)\big)^2\right]\bigg]~.
\end{aligned}
\label{eq:conf-chargedpotential}
\end{equation}
At first order in the spurions, the chiral potential mixes the Higgs with the composite doublets as discussed in Sec.~\ref{sec:higgsmixing}. Once the elementary Higgs acquires a VEV, this mixing induces doublet VEVs. Substituting these back into the potential gives an additional contribution to the neutral-pNGB potential. This contribution scales as $v_{\rm EW}^2f^2$, compared with the $f^4$ terms in Eq.~\eqref{eq:conf-chargedpotential}, and is therefore suppressed by $v_{\rm EW}^2/f^2$. We neglect this correction for $f\gg v_{\rm EW}$.

In the electroweak-preserving vacuum, the doublet bilinears $Q_L\chi_{u,d}$ have zero expectation values, so $\operatorname{Tr}(Y_\chi^\alpha\Pi)=0$. The trace starts at first order in composite-doublet fluctuations, so the $c_A$ and $c_B$ terms contribute only to doublet squared masses at quadratic order. We omit these terms in the following discussion. The dimensionless coefficients in Eq.~\eqref{eq:conf-chargedpotential} encode Higgs exchange and HC dynamics, while the $f^4/N$ prefactor follows large-$N$ counting for the single-trace term~\cite{tHooft:1973al,Witten:1979kh}.

Electroweak gauge interactions also break $SU(12)$ and generate the potential
\begin{equation}
 V_g=C_g f^4\!\left[g^2\sum_{a=1}^3
 \operatorname{Tr}\!\left(T_L^a\Pi(T_L^a)^T\Pi^\dagger\right)
 +g_Y^2\operatorname{Tr}\!\left(T_Y\Pi T_Y^T\Pi^\dagger\right)\right]~,
 \label{eq:conf-gaugepotential}
\end{equation}
where $T_L^a$ and $T_Y$ act on the twelve hyperfermion flavors and $C_g>0$. The triplets, doublets and charged singlets therefore receive a positive gauge contribution to their squared masses in addition to the Yukawa contribution. For the neutral singlets, only the Yukawa potential contributes at this order. However, among the fourteen neutral singlets, we identify a particular direction associated with the broken generator
\begin{equation}
 T_B=\frac{1}{\sqrt{12}}
 \operatorname{diag}(\mathbf{1}_6,-\mathbf{1}_6)~,
 \label{eq:baryon-phase}
\end{equation}
whose associated symmetry is preserved by both the Yukawa and electroweak gauge interactions. Consequently, neither the Yukawa-induced spurion potential nor the electroweak gauge loops can generate a mass for the corresponding Goldstone $\eta_B$. According to the charge assignments in Table~\ref{tab: rep}, this direction coincides with that of the gauged $U(1)_X$ symmetry in the light HC sector. In unitary gauge, $\eta_B$ is eaten by the $U(1)_X$ gauge boson $X_\mu$, which acquires a mass
\begin{equation}
 m_X=\frac{\sqrt{12}}{N}g_X f~,
\end{equation}
where $g_X$ is the $U(1)_X$ gauge coupling. The gauge boson $X_\mu$ can therefore be very heavy for a high HC scale.

\begin{table}[htbp]
\centering
\footnotesize
\setlength{\tabcolsep}{3pt}
\renewcommand{\arraystretch}{1.1}
\setlength{\aboverulesep}{1pt}
\setlength{\belowrulesep}{1.5pt}
\captionsetup{skip=6pt}

\begin{tabular}{lllccc}
\toprule
Electroweak rep.
& Generation indices $(i,j)$
& Eigenmode
& Real modes
& $\Delta m_Y^2/f^2$
& $\Delta m_g^2/f^2$ \\
\midrule

$(\mathbf3,0)$
& $12,13,23$
& --
& $3\times3$
& $\dfrac{2(p_i+p_j)}{N}$
& $8C_gg^2$ \\

\midrule

\multirow{3}{*}{$(\mathbf2,\pm\tfrac12)$}
& $11,22,33$
& --
& $3\times4$
& $\dfrac{2p_i}{N}$
& \multirow{3}{*}{
    $C_g(3g^2+g_Y^2)$
  } \\

\cmidrule(lr){2-5}

& \multirow{2}{*}{$12,13,23$}
& Lighter
& $3\times4$
& $\dfrac{2(p_i+p_j)-q_{ij}}{N}$
& \\

& & Heavier
& $3\times4$
& $\dfrac{2(p_i+p_j)+q_{ij}}{N}$
& \\

\midrule

$(\mathbf1,\pm1)$
& $12,13,23$
& --
& $3\times2$
& $\dfrac{2(p_i+p_j)}{N}$
& $4C_gg_Y^2$ \\

\midrule

\multirow{3}{*}{$(\mathbf1,0)$}
& \multirow{3}{*}{$12,13,23$}
& Lighter
& 3
& $\dfrac{2(u_i-u_j)(d_i-d_j)}{N}$
& 0 \\

& & Middle
& 3
& $\dfrac{2(p_i+p_j)}{N}$
& 0 \\

& & Heavier
& 3
& $\dfrac{2(u_i+u_j)(d_i+d_j)}{N}$
& 0 \\

\cmidrule(lr){2-6}

\multirow{3}{*}{$(\mathbf1,0)$}
& \multirow{3}{*}{Diagonal}
& Lighter
& 1
& $\dfrac{8(S-\Delta)}{3N}$
& 0 \\

& & Heavier
& 1
& $\dfrac{8(S+\Delta)}{3N}$
& 0 \\

& & Relative phases
& 2
& 0
& 0 \\

\cmidrule(lr){2-6}

$(\mathbf1,0)$
& Common phase
& Baryon (eaten)
& 1
& -
& - \\

\bottomrule
\end{tabular}
\caption{Analytical pNGB spectrum for diagonal HC Yukawa matrices $\lambda_u$ and $\lambda_d$. We denote their entries by $u_i\equiv\lambda_{u,i}$ and $d_i\equiv\lambda_{d,i}$, with $0<u_1<u_2<u_3$ and $0<d_1<d_2<d_3$. The squared masses are $m^2=\Delta m_Y^2+\Delta m_g^2$, where the Yukawa contribution is expressed in terms of $p_i=u_i d_i$, $q_{ij}=u_i d_j+u_j d_i$, $S=\sum_i p_i$ and $\Delta=(\sum_i p_i^2-\sum_{i<j}p_i p_j)^{1/2}$.}
\label{tab:conf-pngb-spectrum}
\end{table}

We now focus on the remaining 64 physical Goldstone modes. Since the $c_A$ and $c_B$ terms do not contribute to the axion potential or the neutral-singlet pNGB potential at this order, we set $c_A=c_B=0$ for simplicity in the spectrum calculation below. The analytical spectrum is summarized in Table~\ref{tab:conf-pngb-spectrum}. Within each electroweak representation, the gauge contribution is flavor universal, so that the mass splittings arise entirely from the Yukawa couplings. Throughout this spectrum calculation, we neglect the corrections from $g_X$.

\begin{figure}[htbp]
 \centering
 \includegraphics[width=0.85\linewidth]{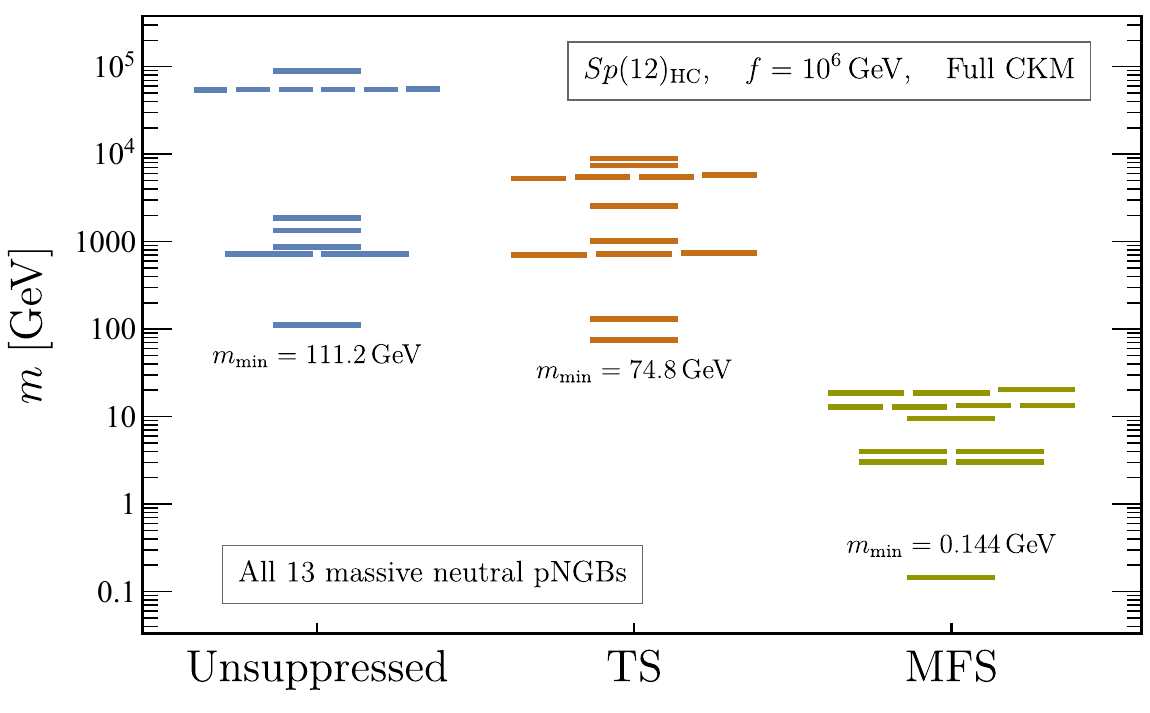}
 \caption{Physical neutral pNGB masses for the unsuppressed reference (blue), TS (orange) and MFS (green), with the full CKM matrix, $f=10^6\,\mathrm{GeV}$ and $N=15$.}
 \label{fig:pNGBspectrum_allbenchmark}
\end{figure}

In the neutral sector, eleven singlets are massive and two flat directions remain, associated with the independent rephasing symmetries of the three generations in the diagonal limit. The common phase corresponds to the baryon Goldstone, while the two relative phases acquire masses once the off-diagonal CKM elements are included. With the full CKM matrix, we numerically verify that all thirteen physical neutral singlets acquire nonzero masses, as illustrated in Fig.~\ref{fig:pNGBspectrum_allbenchmark}. The common numerical inputs are given in Table~\ref{tab:conf-benchmarks}.

Motivated by the Higgs fine-tuning discussed in Sec.~\ref{sec:higgsmixing}, we consider two benchmarks with suppressed HC Yukawa couplings, in addition to the unsuppressed reference with unit singlet overlaps in Eq.~\eqref{eq:flavormatching}, as in Ref.~\cite{Valenti:2022tsc}. In the top-suppressed (TS) benchmark, we take the top singlet overlap to be $\epsilon_t=10^{-2}$ and keep the other overlaps at unity. This choice suppresses the top-partner Yukawa coupling, which dominates the Higgs mass correction in the unsuppressed case. For the multiflavor-suppressed (MFS) benchmark, we suppress the up- and down-type singlet overlaps of the second and third generations, bringing their HC Yukawa couplings down to the same order as the first-generation Yukawas, $\mathcal O(10^{-5})$. The flavor overlaps for the reference and both benchmarks are also listed in Table~\ref{tab:conf-benchmarks}.

\begin{table}[htbp]
\centering
\footnotesize
\setlength{\tabcolsep}{3pt}
\renewcommand{\arraystretch}{1.2}

\begin{tabular}{@{}llccc@{}}
\toprule
Common input & Symbol
& \multicolumn{3}{c}{Value} \\
\midrule

Up-type Yukawas
& $(y_u,\,y_c,\,y_t)$
& \multicolumn{3}{c}{
$(1.242\times10^{-5},\,7.318\times10^{-3},\,0.9353)$
} \\

Down-type Yukawas
& $(y_d,\,y_s,\,y_b)$
& \multicolumn{3}{c}{
$(2.702\times10^{-5},\,5.341\times10^{-4},\,0.02406)$
} \\

CKM parameters
& $(s_{12},\,s_{23},\,s_{13},\,\delta_{\rm CKM})$
& \multicolumn{3}{c}{
$(0.225,\,0.041,\,0.0036,\,1.2)$
} \\

Yukawa coefficients
& $(c_{ud},\,c_A,\,c_B)$
& \multicolumn{3}{c}{$(-1,\,0,\,0)$} \\

Gauge coefficient
& $C_g$
& \multicolumn{3}{c}{$2.5$} \\

Electroweak couplings
& $(g,\,g_Y)$
& \multicolumn{3}{c}{$(0.60,\,0.38)$} \\

\midrule
\modelchange{Singlet overlap} & Symbol
& Reference & TS & MFS \\
\midrule

Up-type singlets
& $S_u$
& $\mathbf{1}_3$
& $\operatorname{diag}(1,\,1,\,10^{-2})$
& $\operatorname{diag}(1,\,5\times10^{-3},\,2\times10^{-5})$ \\

Down-type singlets
& $S_d$
& $\mathbf{1}_3$
& $\mathbf{1}_3$
& $\operatorname{diag}(1,\,5\times10^{-2},\,6.7\times10^{-4})$ \\

\bottomrule
\end{tabular}

\caption{Common numerical inputs adapted from Ref.~\cite{ParticleDataGroup:2026mpi} and \modelchange{singlet overlaps} for the unsuppressed reference and the TS and MFS benchmarks.}
\label{tab:conf-benchmarks}
\end{table}

Figure~\ref{fig:pNGBspectrum_allbenchmark} shows the resulting neutral pNGB spectra for the three flavor configurations at $f=10^6\,\mathrm{GeV}$ and $N=15$. In the unsuppressed reference, the singlet masses span approximately $10^2$--$10^5\,\mathrm{GeV}$. In TS, however, the suppression of the top-partner Yukawa coupling mainly lowers the heaviest singlet masses to about $10^4\,\mathrm{GeV}$. In MFS, the suppression extends to multiple HC Yukawa couplings and lowers the entire neutral spectrum. In this case, the lightest singlet has a mass of about $0.14\,\mathrm{GeV}$, compared with $75\,\mathrm{GeV}$ in TS.

Beyond the Goldstone spectrum, the flavor configurations also affect the HC-induced axion potential and the Higgs mass correction, which we examine in the following subsections.

\subsection{Confinement-induced axion susceptibility}
\label{subsec:conf-susceptibility}

A chiral rotation transfers the axion-dependent angle $\bar\theta_{\rm HC}$ of Eq.~\eqref{eq:phasealignment} to the Yukawa couplings in Eq.~\eqref{eq:conf-chargedpotential}. In the electroweak-singlet pNGB sector, only the first term, proportional to $c_{ud}$, depends on this angle, since the $c_A$ and $c_B$ terms vanish. For real, flavor-aligned Yukawas, minimizing this singlet potential, Eq.~\eqref{eq:pNGB_neutral_yukawa_potential}, gives the axion potential near its minimum (see Appendix~\ref{app:dashenalignment} for details),
\begin{equation}
    V_{\rm HC}(a_1,a_2)
    \simeq
    -\frac{2|c_{ud}|}{N}f^4
    \sum_{i=1}^{3}
    p_i
    \cos\left[
    \frac{
    \displaystyle\theta_1+\theta_2
    +\frac{a_1}{f_{a1}}
    +\frac{a_2}{f_{a2}}
    }{
    \displaystyle p_i
    \sum_{j=1}^{3}p_j^{-1}
    }
    \right]~,
\end{equation}
where $p_i=u_i d_i$ is the HC Yukawa product for generation $i$. The curvature with respect to $a_1/f_{a1}+a_2/f_{a2}$ defines the HC susceptibility
\begin{equation}
    \chi_{\rm HC}
    =
    \frac{2|c_{ud}|}{N}f^4
    \left(
    \sum_{i=1}^{3}\frac{1}{u_{i}d_{i}}
    \right)^{-1}~. \label{eq: chi_tc}
\end{equation}

Similar to QCD susceptibility, the HC susceptibility in Eq.~\eqref{eq: chi_tc} is most sensitive to the smallest Yukawa products from the same generation. In the unsuppressed case, the first generation dominates the sum. As long as the other products remain much larger, the suppression of the larger HC Yukawa couplings has little impact on the susceptibility. In the TS benchmark, the first generation still dominates after we suppress the top-partner Yukawa coupling. In MFS, all six HC Yukawas are of comparable size, so the three terms in the sum are of similar magnitude. For the numerical inputs in Table~\ref{tab:conf-benchmarks}, we obtain
\begin{equation}
 \chi_{\rm HC}\simeq\frac{2|c_{ud}|}{N} f^4\times
 \begin{cases}
  3.35\times10^{-10}~ & \text{unsuppressed or TS}~,\\
  1.4\times10^{-10}~ & \text{MFS}~,
 \end{cases}
 \label{eq:conf-chi-aligned-allflavor}
\end{equation}
where $\chi_{\rm HC}$ remains essentially unchanged in TS and decreases by just an $\mathcal{O}(1)$ factor in MFS. This feature allows us to suppress the Higgs mass correction while maintaining a sizable confinement-induced axion mass, as we discuss in the following subsection.

\subsection{Reduced Higgs tuning from fermion mixing}
\label{subsec:conf-tuning}

The up- and down-type Yukawa contributions interfere when both mix the elementary Higgs with the same composite doublet. For positive, flavor-degenerate doublet squared masses the Higgs mass correction is
\begin{equation}
 |\delta m_H^2|_{\rm mix}
 =C_{\rm mix}f^2\Bigl[
 \operatorname{Tr}(\lambda_u^\dagger\lambda_u+\lambda_d^\dagger\lambda_d)
 +2\operatorname{Re}\operatorname{Tr}(\lambda_uR_0\lambda_d^TL_0)\Bigr]~,
 \label{eq:flavortuning}
\end{equation}
where $C_{\rm mix}>0$ is the dimensionless matching coefficient normalized to the single-source limit. In Eq.~\eqref{eq:conf-neutral-orientation}, $L$ and $R$ describe flavor pairing in the electroweak-singlet $Q_L Q_L$ and $\chi_u\chi_d$ condensates, respectively, and $L_0$ and $R_0$ are their vacuum values. For real, flavor-aligned Yukawas the correction reduces to
\begin{equation}
 |\delta m_H^2|_{\rm mix}\simeq C_{\rm mix} f^2\sum_{i=1}^3 (u_i+d_i)^2~.
 \label{eq:conf-tune-aligned}
\end{equation}
It shows that both large HC Yukawas and a large $f$ enhance the Higgs mass correction, consistent with our discussion in Sec.~\ref{sec:higgsmixing}. At high $f$, we can reduce this correction through the fermion mixing introduced in Sec.~\ref{sec: lighttcf}. However, smaller HC Yukawas also weaken the axion potential, as shown in Eq.~\eqref{eq: chi_tc}. While $\chi_{\rm HC}$ is most sensitive to the smallest Yukawa products, the largest Yukawas dominate the Higgs mass correction in Eq.~\eqref{eq:conf-tune-aligned}. We can therefore balance these two effects by suppressing the larger HC Yukawas towards the first-generation values.

\begin{figure}[htbp]
 \centering
 \includegraphics[width=0.64\linewidth]{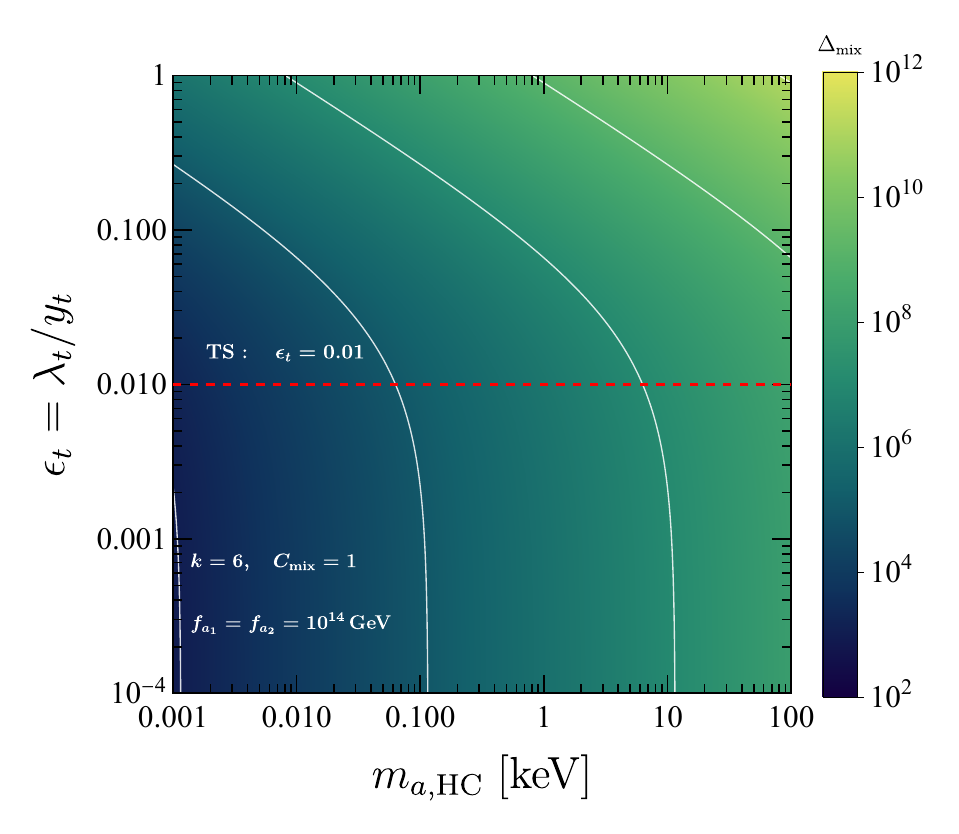}
 \caption{Higgs tuning $\Delta_{\rm mix}$ as a function of the confinement-induced axion mass $m_{a,HC}$ and the top Yukawa suppression factor $\epsilon_t$ in the $Sp(12)$ model. Here and in Fig.~\ref{fig:allsup-comparison} we use $k=6$ ($N=15$), $f_{a1}=f_{a2}=10^{14}\,\mathrm{GeV}$ and the quark Yukawa inputs of Ref.~\cite{ParticleDataGroup:2026mpi}.}
 \label{fig:conf-toponly_Delta}
\end{figure}

We define the axion mass induced by HC as $m_{a,\rm HC}^2=\chi_{\rm HC}(1/f_{a1}^2+1/f_{a2}^2)$~. In the unsuppressed reference, the top Yukawa $y_t\sim\mathcal{O}(1)$ dominates the Higgs mass correction. For the TS benchmark, Fig.~\ref{fig:conf-toponly_Delta} shows $\Delta_{\rm mix}$ in Eq.~\eqref{eq: deltamix} in terms of $m_{a,\rm HC}$ and $\epsilon_t$~.

At fixed $\epsilon_t$, a larger confinement-induced axion mass requires a larger $f$ and hence greater tuning. As shown in Sec.~\ref{subsec:conf-susceptibility}, the first generation still dominates $\chi_{\rm HC}$ in TS. We can therefore reduce $\epsilon_t$ with little impact on the axion mass at fixed $f$. At fixed $m_{a,\rm HC}$, $\Delta_{\rm mix}$ decreases by approximately three orders of magnitude as $\epsilon_t$ decreases from unity to $10^{-2}$. At this point, the bottom Yukawa dominates the Higgs mass correction. Further suppression of the top-partner Yukawa offers little improvement unless we also suppress the other large HC Yukawas.

\begin{figure}[htbp]
 \centering
 \includegraphics[width=\linewidth]{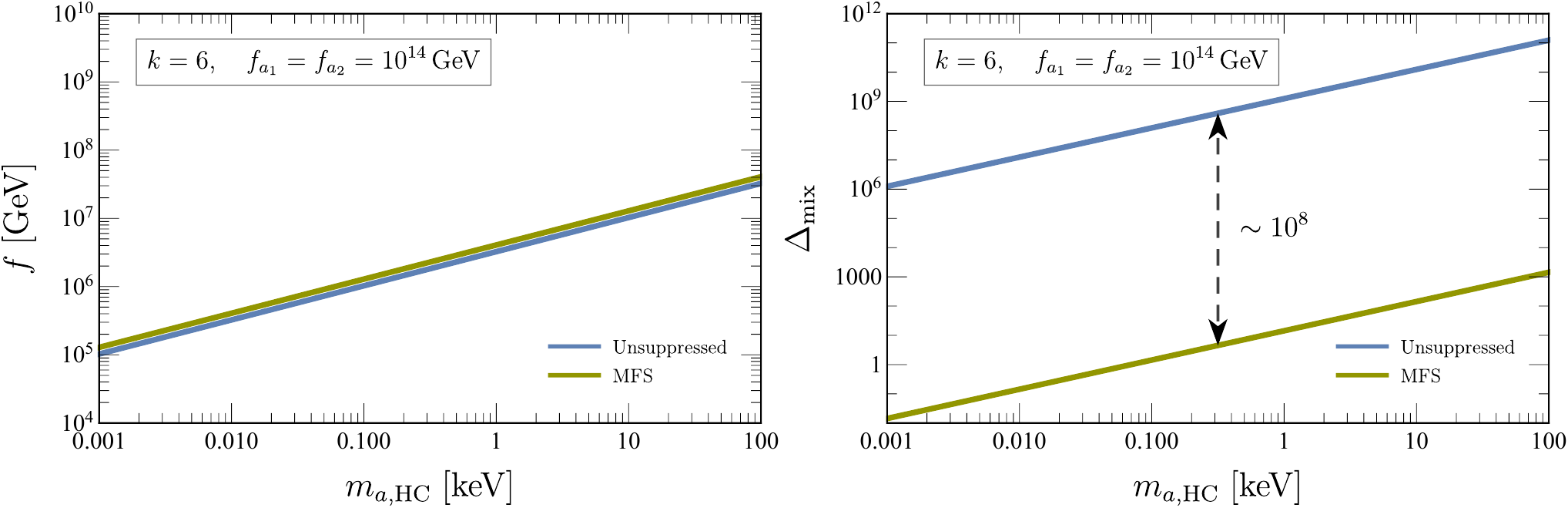}
 \caption{Decay constant $f$ and Higgs tuning $\Delta_{\rm mix}$ as functions of the confinement-induced axion mass $m_{a,HC}$ in the MFS (green) and unsuppressed (blue) cases.}
 \label{fig:allsup-comparison}
\end{figure}

Meanwhile, the second- and third-generation Yukawa products in TS remain much larger than $u_1d_1$. This motivates us to suppress them towards the first-generation values in the MFS benchmark. All six HC Yukawas are then of $\mathcal{O}(10^{-5})$. Figure~\ref{fig:allsup-comparison} compares the decay constant $f$ and the tuning $\Delta_{\rm mix}$ in MFS and the unsuppressed reference at fixed $m_{a,\rm HC}$~.

As shown in Sec.~\ref{subsec:conf-susceptibility}, the susceptibility decreases by only an $\mathcal{O}(1)$ factor in MFS. A slightly larger $f$ is therefore sufficient to reproduce the same axion mass, as shown in the left panel of Fig.~\ref{fig:allsup-comparison}. More importantly, as shown in the right panel, the smaller HC Yukawas reduce $\Delta_{\rm mix}$ by about eight orders of magnitude.

\section{Small instantons}
\label{sec:instanton}

In addition to HC confinement, short-distance instantons of $Sp(2k)$ generate an independent contribution to the axion potential in Eq.~\eqref{eq:alignedpotential}. Its susceptibility $\chi_{\rm SI}$ depends on the gauge coupling at the symmetry-breaking scale $v_\Sigma$ and on the fermion masses that saturate the instanton zero modes \cite{Csaki:2019instanton,Csaki:2023ziz}.

\subsection{Fermionic zero modes and the small-instanton susceptibility}
\label{subsec:si-general}

\begin{figure}[htbp]
 \centering
 \includegraphics[width=0.43\linewidth]{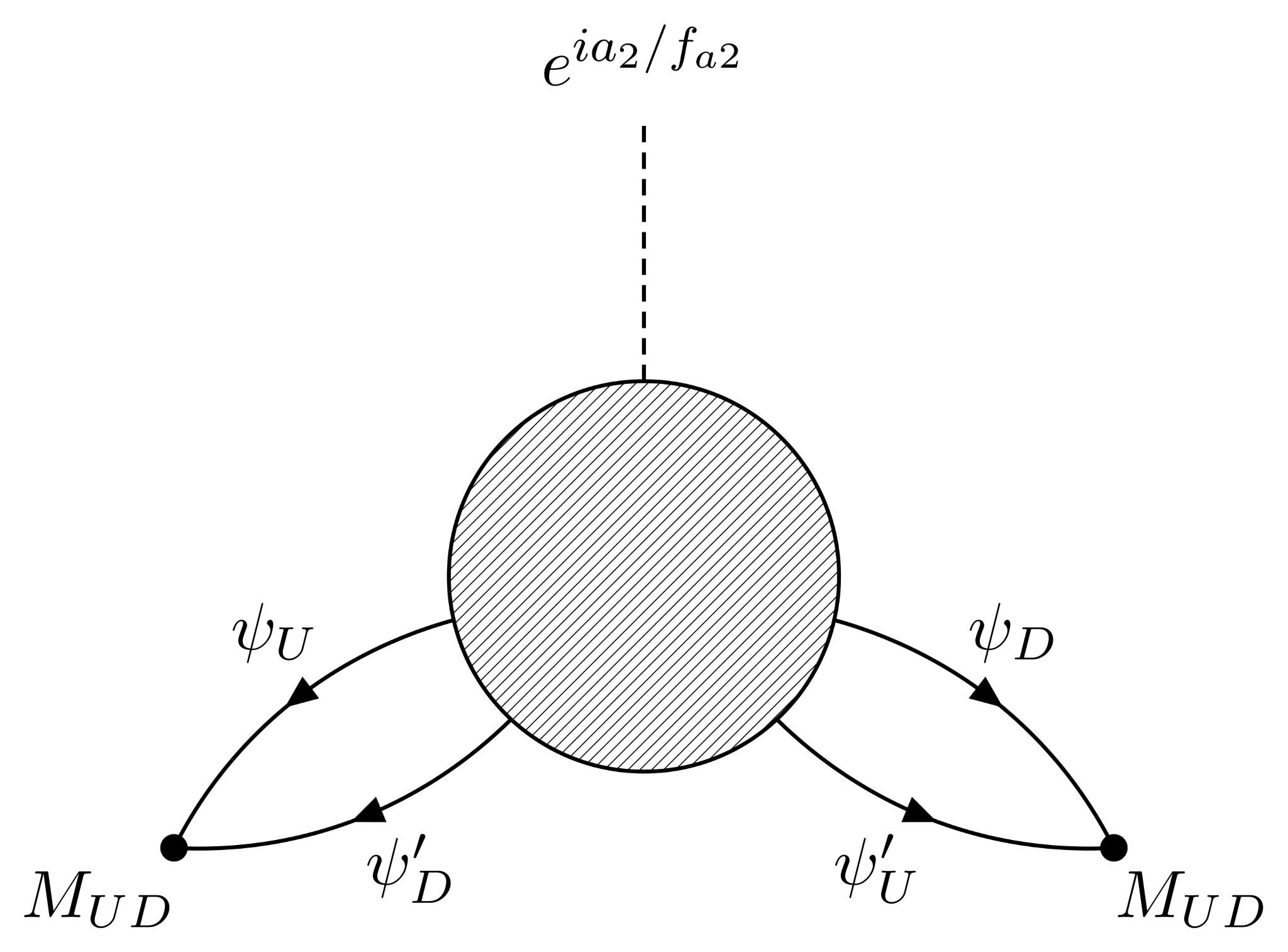}
 \caption{Schematic $Sp(2k)$ instanton vertex for one generation. The fermionic zero modes are saturated by the mass insertions $M_{UD}$, while the dashed line denotes the axion-dependent phase.}
 \label{fig:si-vertex}
\end{figure}

The symmetry breaking at $v_\Sigma$ suppresses $Sp(2k)$ instantons with sizes $\rho\gtrsim 1/v_\Sigma$, while the remaining small instantons generate the potential $V_{\rm SI}=-\chi_{\rm SI}\cos\bar\theta_{\rm SI}$ discussed in Sec.~\ref{sec:phases}. The amplitude $\chi_{\rm SI}$ depends on the instanton density and the mass insertions that saturate the fermionic zero modes, as illustrated in Fig.~\ref{fig:si-vertex}.

The axion enters the instanton vertex through the phase $e^{ia_2/f_{a2}}$, while the mass terms in Eq.~\eqref{eq:mixing} pair the fermionic zero modes. Near the upper end of the size range, $\rho\sim 1/v_\Sigma$, each mass insertion with $M\ll v_\Sigma$ suppresses the amplitude. For $M\gg v_\Sigma$, however, the fermion has a Compton wavelength much shorter than the characteristic instanton size and consequently decouples from the explicit zero-mode factors at this scale. Intrinsically, the instanton effect is nonperturbative and admits a semiclassical estimate within the dilute instanton gas approximation. Following Ref.~\cite{Csaki:2023ziz}, we require $e^{-2\pi/\alpha_2(v_\Sigma)}\ll1$. For the numerical analysis, we adopt the restriction $\alpha_2(v_\Sigma)<1$.

\modelchange{We work in a flavor basis in which $M_{UD}=\operatorname{diag}(M_1,M_2,M_3)$, where $M_i$ are the nonnegative singular values of $M_{UD}$. The matrices $Y_{\Sigma u}$ and $Y_{\Sigma d}$ remain general.} Following Refs.~\cite{Agrawal:2017ksf,Csaki:2023ziz}, the susceptibility reads
\begin{equation}
 \modelchange{\chi_{\rm SI}\simeq 2\int_0^{1/v_\Sigma}\frac{d\rho}{\rho^5}\,
 \mathcal D_{Sp}\!\left(\alpha_2(1/\rho)\right)
 \prod_{i:\,M_i<1/\rho}(\rho M_i)^2~,}
 \label{eq:si-rho}
\end{equation}
where the one-loop density factor is
\begin{equation}
 \mathcal D_{Sp}(\alpha_2)=\kappa_{Sp(2k)}
 \left(\frac{2\pi}{\alpha_2}\right)^{2(k+1)}e^{-2\pi/\alpha_2}~.
 \label{eq:si-density}
\end{equation}
A unit-charge instanton has one zero mode per active Weyl fundamental, so the pairwise saturation of these modes requires $n_W(1/\rho)/2$ insertions, where $n_W(\mu)$ counts the active Weyl fundamentals at the scale $\mu$. \modelchange{For each generation with $M_i<1/\rho$, the two bilinears in Eq.~\eqref{eq:mixing} saturate four zero modes and give the factor $(\rho M_i)^2$. At $\rho=1/v_\Sigma$, only generations with $M_i<v_\Sigma$ contribute to this product.}

To determine which instanton sizes dominate the integral, the RG evolution of $\alpha_2$ is considered, with a $Sp(2k)$ one-loop coefficient in Eq.~\eqref{eq:conf-beta} as
\begin{equation}
 b_{Sp}(\mu)=\frac{11}{3}(k+1)-\frac{n_W(\mu)}{3}-\frac{n_S(\mu)}{6}~,
 \label{eq:si-beta}
\end{equation}
where $n_S(\mu)$ counts the active complex scalar fundamentals at the scale $\mu$. In particular, the bifundamental scalar $\Sigma$ contributes $n_S=N=2k+3$ above $v_\Sigma$. Following Ref.~\cite{Agrawal:2017ksf}, we evaluate the polynomial prefactor at $v_\Sigma$ and retain the one-loop running in the exponential. In the benchmarks below, $b_{Sp}(v_\Sigma)+n_W(v_\Sigma)/2>4$, so the size integral is dominated by $\rho\sim1/v_\Sigma$. We therefore evaluate $b_{Sp}$ and $n_W$ at this scale.
The integrand in Eq.~\eqref{eq:si-rho} then scales as $\rho^{b_{Sp}+n_W/2-5}$, giving
\begin{equation}
 \modelchange{\chi_{\rm SI}\simeq
 \frac{2v_\Sigma^4\,\mathcal D_{Sp}\!\left(\alpha_2(v_\Sigma)\right)}
 {b_{Sp}(v_\Sigma)+n_W(v_\Sigma)/2-4}
 \prod_{i:\,M_i<v_\Sigma}\!\left(\frac{M_i}{v_\Sigma}\right)^2~,}
 \label{eq:si-generalnda}
\end{equation}
with 
\begin{equation}
 \kappa_{Sp(2k)}\sim\kappa_{SU(k+1)}
 =\frac{0.466\,e^{-1.679(k+1)}}{k!\,(k-1)!}~,
\end{equation}
{where the $SU(k+1)$ coefficient is taken from Ref.~\cite{Schafer:1996wv}. We use it as a normalization estimate for $Sp(2k)$, guided by the shared dual Coxeter number.}

\subsection{Susceptibility in the TS and MFS benchmarks}
\label{subsec:si-topsuppressed}

The small-instanton susceptibility in Eq.~\eqref{eq:si-generalnda} depends on the gauge coupling $\alpha_2(v_\Sigma)$. At fixed $v_\Sigma$, Eq.~\eqref{eq:si-alphaf} relates this coupling to the Goldstone decay constant $f$. We evaluate $\chi_{\rm SI}$ as a function of $f$ for the TS and MFS benchmarks at $v_\Sigma=10^{14}\,\GeV$.

\begin{figure}[htbp]
 \centering
 \includegraphics[width=0.78\linewidth]{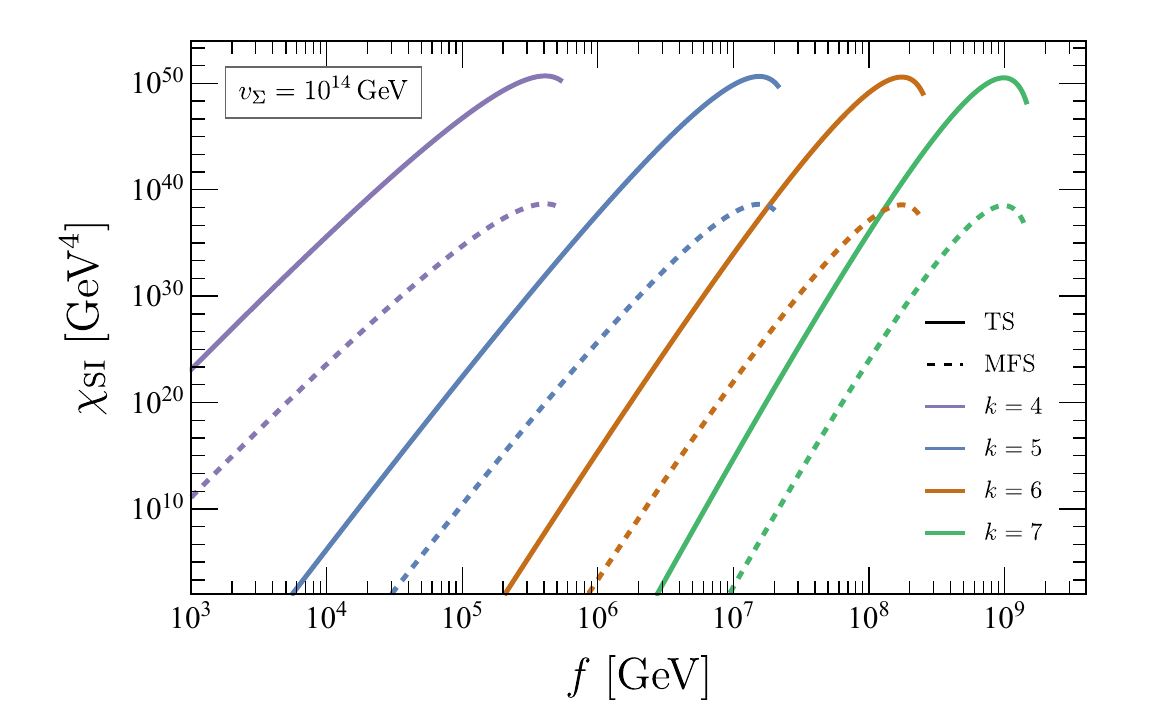}
 \caption{Small-instanton susceptibility as a function of $f$ for $k=4,5,6,7$. Solid and dashed curves correspond to TS and MFS, respectively.}
 \label{fig:si-topsuppressed}
\end{figure}

Computing $\chi_{\rm SI}$ for the TS and MFS benchmarks requires the explicit fermion masses in the zero-mode factors of Eq.~\eqref{eq:si-generalnda}. Table~\ref{tab:si-inputs} specifies these masses and the ultraviolet Yukawa couplings that reproduce the flavor overlaps in Table~\ref{tab:conf-benchmarks}. \modelchange{For both benchmarks, we take $Y_{\Sigma u}$ and $Y_{\Sigma d}$ to be diagonal in the same basis as $M_{UD}$.} Figure~\ref{fig:si-topsuppressed} shows the corresponding susceptibilities.

\begin{table}[htbp]
 \centering
 \renewcommand{\arraystretch}{1.17}
 \begin{tabular}{lcc}
 \toprule
 & TS & MFS \\
 \midrule
 $M_{UD}/v_\Sigma$ & $\operatorname{diag}(10,10,10^{-2})$ & $\operatorname{diag}(10,10^{-3},10^{-5})$ \\
 $Y_{\Sigma u}$ & $\sim\mathbf 1_3$ & $\operatorname{diag}(0.1,0.2,0.5)$ \\
 $Y_{\Sigma d}$ & $\ll 10^{-2}\,\mathbf 1_3$ & $\operatorname{diag}(0.1,0.02,0.015)$ \\
 \midrule
 $n_W(v_\Sigma)$ & $4$ & $8$ \\
 $b_{Sp}(v_\Sigma)$ & $(20k+11)/6$ & $(20k+3)/6$ \\
 \bottomrule
 \end{tabular}
 \caption{\modelchange{Singlet mass matrix and Yukawa couplings for the TS and MFS benchmarks.} The rows below the dividing line give the derived number of active Weyl fundamentals and the one-loop coefficient of $Sp(2k)$ at $v_\Sigma$.}
 \label{tab:si-inputs}
 \label{eq:si-topsuppressedbenchmark}
 \label{eq:si-multiflavoursuppressedbenchmark}
\end{table}

In both benchmarks, the susceptibility rises rapidly with $f$ over the weak-coupling part of each curve. At fixed $k$, a larger $f$ corresponds to a larger $\alpha_2(v_\Sigma)$ and hence weaker exponential suppression. As $k$ increases, the same coupling is reached at larger $f$, which shifts the curves to the right. Near the upper end of each curve, the decrease of the polynomial prefactor in Eq.~\eqref{eq:si-density} overtakes the increase of the exponential factor, producing a turnover. The rising branch at weaker coupling is therefore better controlled than the region near the peak, where the coupling goes large.

The third-generation singlets saturate the TS vertex, while the second- and third-generation singlets contribute in MFS. Consequently, the four additional Weyl zero modes in MFS require two further mass insertions. Together with the smaller active singlet masses, these insertions reduce the dimensionless mass factor from $10^{-4}$ in TS to $10^{-16}$ in MFS, a suppression of twelve orders of magnitude. At sufficiently large $f$, the MFS susceptibility can still exceed the QCD susceptibility and generate a sizable axion mass, as discussed in Sec.~\ref{sec:numero}.

\section{Phenomenology}\label{sec:numero}

We study the axion masses, mixing and photon couplings in the TS and MFS benchmarks and compare them with experimental constraints. We also examine possible collider signals of the light electroweak-singlet pNGBs.

\subsection{Axion spectrum and mixing}\label{subsec:heavy-spectrum}

The axion potential in Eq.~\eqref{eq:alignedpotential} receives contributions from QCD, HC confinement and small $Sp(2k)$ instantons. Near the minimum, its quadratic part is
\begin{equation}
 V^{(2)}=\frac{\chi_{\rm QCD}}{2}\!\left(\frac{a_1}{f_{a1}}\right)^2
 +\frac{\chi_{\rm HC}}{2}\!\left(\frac{a_1}{f_{a1}}+ \frac{a_2}{f_{a2}}\right)^2+\frac{\chi_{\rm SI}}{2}\!\left(\frac{a_2}{f_{a2}}\right)^2~,
 \label{eq:ha-quadratic}
\end{equation}
where $\chi_{\rm HC}$ and $\chi_{\rm SI}$ are given in Eqs.~\eqref{eq: chi_tc} and~\eqref{eq:si-generalnda}, respectively. The mass matrix then reads
\begin{equation}
 \mathcal M_a^2=
 \begin{pmatrix}
 \dfrac{\chi_{\rm QCD}+\chi_{\rm HC}}{f_{a1}^{2}}
   &\dfrac{\chi_{\rm HC}}{f_{a1}f_{a2}}\\[7pt]
 \dfrac{\chi_{\rm HC}}{f_{a1}f_{a2}}
   &\dfrac{\chi_{\rm HC}+\chi_{\rm SI}}{f_{a2}^{2}}
 \end{pmatrix}~.
 \label{eq:ha-matrix}
\end{equation}
We diagonalize this matrix and denote its heavier and lighter eigenstates by $a_+$ and $a_-$, respectively. With $\theta_{aa}$ measured from $a_1$ toward the heavy state, the rotation is
\begin{equation}
 \begin{pmatrix}a_+\\a_-\end{pmatrix}
 =\begin{pmatrix}
 \cos\theta_{aa}&\sin\theta_{aa}\\
 -\sin\theta_{aa}&\cos\theta_{aa}
 \end{pmatrix}
 \begin{pmatrix}a_1\\a_2\end{pmatrix}~,
 \qquad 0\leq\theta_{aa}\leq\frac{\pi}{2}~.
 \label{eq:ha-rotation}
\end{equation}
We take $f_{a1}=f_{a2}\equiv f_a$ throughout this section. The masses and mixing angle then simplify to
\begin{align}
 \chi_{\rm HC}\gg\chi_{\rm SI}~,\chi_{\rm QCD}:&\qquad
 m_+^2\simeq\frac{2\chi_{\rm HC}}{f_a^2}~,\quad
 m_-^2\simeq\frac{\chi_{\rm SI}+\chi_{\rm QCD}}{2f_a^2}~,\quad
 \theta_{aa}\simeq\frac{\pi}{4}~,
 \nonumber\\
 \chi_{\rm SI}\gg\chi_{\rm HC}\gg\chi_{\rm QCD}:&\qquad
 m_+^2\simeq\frac{\chi_{\rm SI}}{f_a^2}~,\quad
 m_-^2\simeq\frac{\chi_{\rm HC}}{f_a^2}~,\quad
 \theta_{aa}\simeq\frac{\pi}{2}~.
 \label{eq:ha-limits}
\end{align}
When HC dominates, $a_+\simeq(a_1+a_2)/\sqrt{2}$, while QCD sets the mass of $a_-\simeq(-a_1+a_2)/\sqrt{2}$ for $\chi_{\rm SI}\ll\chi_{\rm QCD}$. In the intermediate hierarchy $\chi_{\rm QCD}\ll\chi_{\rm SI}\ll\chi_{\rm HC}$, small instantons set the light mass and both states are heavier than a QCD axion at the same $f_a$. In the second limit of Eq.~\eqref{eq:ha-limits}, the heavy state approaches $a_2$ and HC sets the light mass. QCD is negligible for the full spectrum only when both $\chi_{\rm HC}$ and $\chi_{\rm SI}$ far exceed $\chi_{\rm QCD}$. In the numerical diagonalization we retain all three susceptibilities.

\begin{figure}[htbp]
 \centering
 \includegraphics[width=\linewidth]{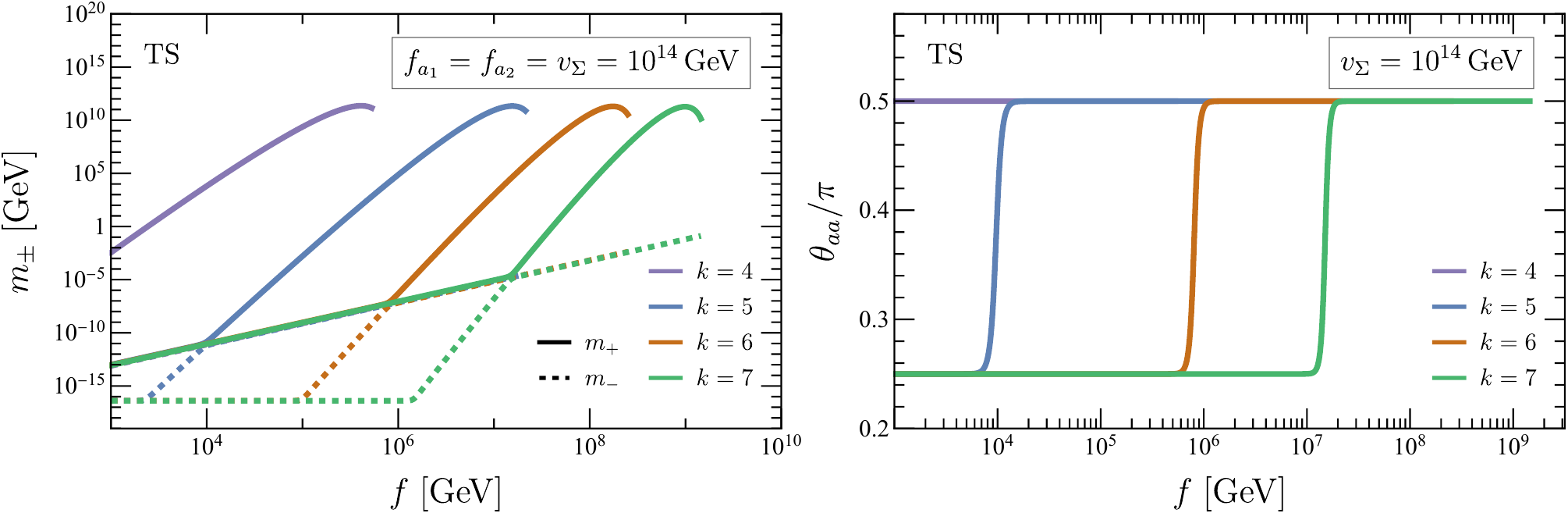}
 \caption{Axion masses (left) and mixing angle (right) in the TS benchmark as functions of $f$. Solid and dotted curves denote $m_+$ and $m_-$, respectively. The legend identifies the curves for $k=4,5,6,7$.}
 \label{fig:ha-top}
\end{figure}

\begin{figure}[htbp]
 \centering
 \includegraphics[width=\linewidth]{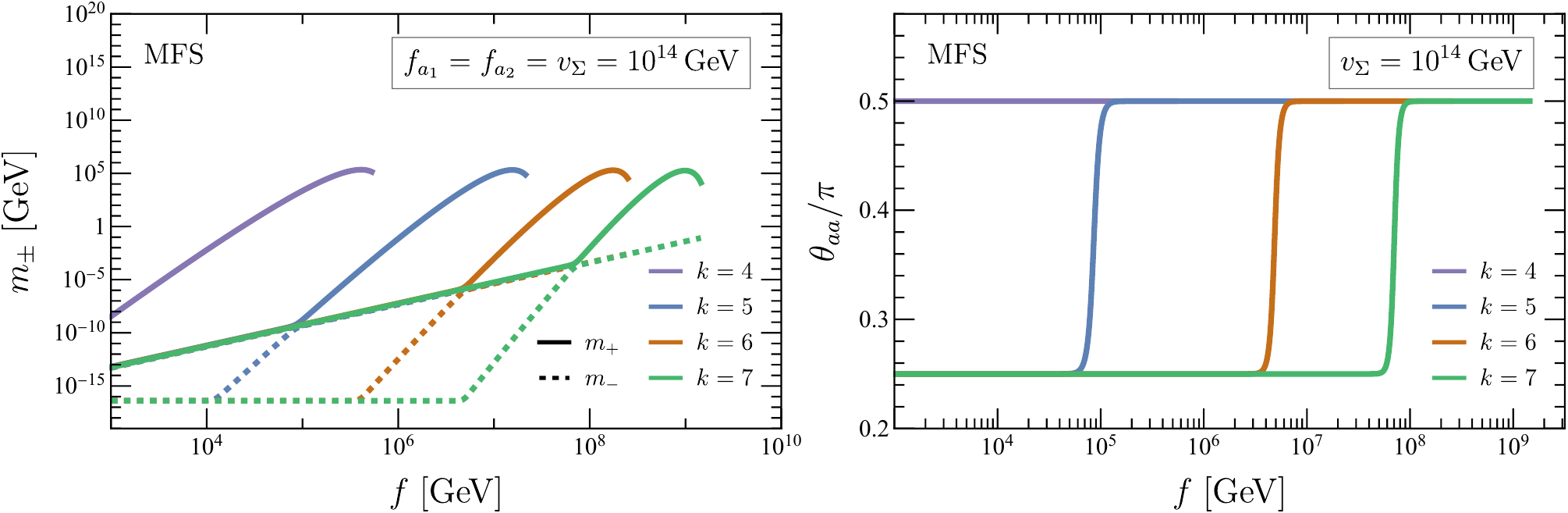}
 \caption{Axion masses and mixing angle in the MFS benchmark. Colors and line styles follow Fig.~\ref{fig:ha-top}.}
 \label{fig:ha-multi}
\end{figure}

Figures~\ref{fig:ha-top} and~\ref{fig:ha-multi} show both benchmarks at $f_a=v_\Sigma=10^{14}\,\GeV$, with $\epsilon_t=0.01$ in TS (Table~\ref{tab:conf-benchmarks}). Values of $f_a<v_\Sigma$ are also possible. At fixed susceptibilities, both axion masses increase in proportion to $1/f_a$. For $k=5,6,7$, the light mass starts on a QCD plateau. As $f$ increases, small instantons overtake QCD while HC still sets the heavy mass and $\theta_{aa}$ remains near $\pi/4$. The angle rises once the two heavy-mass contributions become comparable. On the upper plateau at $\pi/2$, small instantons dominate the heavy mass and the state points along $a_2$. The transition shifts to larger $f$ with increasing $k$. For $k=4$, however, the heavy state lies on the upper plateau throughout the plotted range.

At $f=10^6\,\GeV$ and $k=6$, the TS masses are $m_+\simeq490\,\mathrm{eV}$ and $m_-\simeq66\,\mathrm{eV}$. Small instantons set the mass of $a_+\simeq a_2$, and HC sets that of $a_-\simeq-a_1$. The corresponding MFS masses are $60\,\mathrm{eV}$ and $3.4\times10^{-4}\,\mathrm{eV}$, respectively. With $\theta_{aa}\simeq\pi/4$, the nearly symmetric state receives its mass from HC confinement and the nearly antisymmetric state from small instantons. All four masses exceed the conventional QCD axion mass of about $6\times10^{-8}\,\mathrm{eV}$ at the same $f_a$. The smaller fermion masses and extra mass insertions needed to saturate the zero modes in MFS suppress $\chi_{\rm SI}$. The MFS spectrum is consequently lighter, with a longer QCD plateau and a mixing transition at larger $f$.

\subsection{Axion quality}\label{subsec:axion-quality}

Quantum gravity may generate Planck-suppressed operators that explicitly break either PQ symmetry~\cite{Kamionkowski:1992mf,Holman:1992us,Barr:1992qq,Ghigna:1992iv,Dine:2022Quality}. If such an operator carries an independent CP phase, it can displace the vacuum from the CP-conserving minimum. For each PQ field $\Phi_i=(f_a/\sqrt{2})e^{ia_i/f_a}$, we consider
\begin{equation}
 \Delta V_{{\rm grav},i}
 =\frac{c_{d,i}\Phi_i^d}{M_{\rm Pl}^{d-4}}+\mathrm{h.c.}
 =2|c_{d,i}|\frac{(f_a/\sqrt{2})^d}{M_{\rm Pl}^{d-4}}
 \cos\!\left(d\frac{a_i}{f_a}+\delta_i\right)~,
 \qquad i=1,2~,
 \label{eq:quality-gravity}
\end{equation}
where $M_{\rm Pl}=G_N^{-1/2}\simeq1.22\times10^{19}\,\GeV$ is the unreduced Planck mass and $\delta_i$ denotes the phase relative to the common minimum in Eq.~\eqref{eq:ha-quadratic}.

\begin{figure}[htbp]
 \centering
 \includegraphics[width=0.494\linewidth]{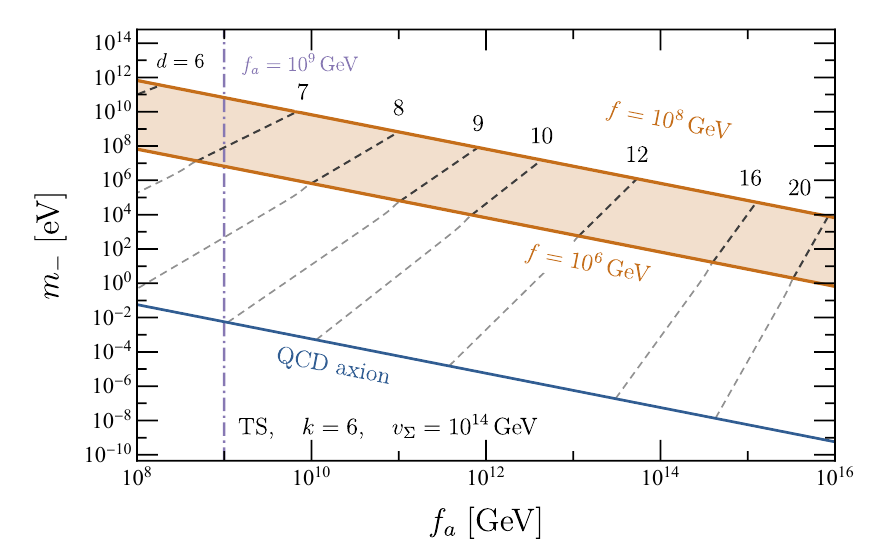}\hfill
 \includegraphics[width=0.494\linewidth]{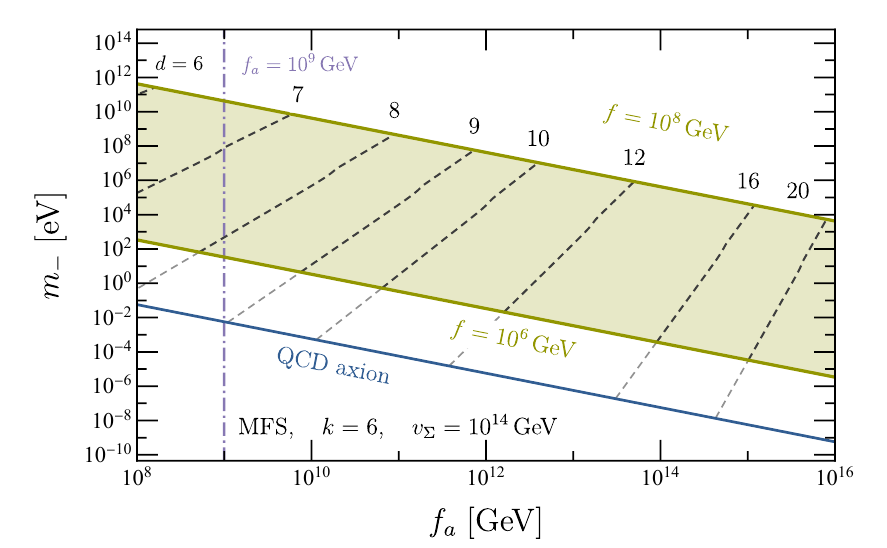}
 \caption{Axion quality in the TS and MFS benchmarks of Sec.~\ref{subsec:heavy-spectrum} is shown in the left and right panels, respectively, for $k=6$ and $v_\Sigma=10^{14}\,\GeV$. The lower and upper boundaries of each shaded band correspond to $f=10^6\,\GeV$ and $10^8\,\GeV$, respectively. The solid blue line denotes the QCD axion, and the vertical dash-dotted line marks $f_a=10^9\,\GeV$. For a given operator dimension $d$, the region above the corresponding dashed contour satisfies the strong CP bound.}
 \label{fig:quality-bands}
\end{figure}

We take $k=6$ and restrict the scan to $10^6\,\GeV\leq f\leq10^8\,\GeV$, where the lighter axion lies above the QCD plateau in both benchmarks, as shown in Figs.~\ref{fig:ha-top} and~\ref{fig:ha-multi}. Since $\chi_{\rm HC},\chi_{\rm SI}\gg\chi_{\rm QCD}$ throughout this range, we neglect the QCD contribution in Eq.~\eqref{eq:ha-quadratic}. For each operator in Eq.~\eqref{eq:quality-gravity}, we minimize the perturbed axion potential with respect to both axions. To leading order in $\Delta V_{{\rm grav},i}$, we obtain
\begin{equation}
 |\Delta\bar\theta_{\rm QCD}^{(i)}|
 \simeq 2d\,|c_{d,i}\sin\delta_i|\,
 \frac{(f_a/\sqrt{2})^d}{M_{\rm Pl}^{d-4}}
 \times\begin{cases}
  \dfrac{1}{\chi_{\rm HC}}+\dfrac{1}{\chi_{\rm SI}} & i=1~,\\[7pt]
  \dfrac{1}{\chi_{\rm SI}} & i=2~.
 \end{cases}
 \label{eq:quality-shift}
\end{equation}
Both inverse susceptibilities enter the shift for $i=1$ because HC confinement fixes $a_1+a_2$, while small instantons fix $a_2$. At fixed $d$ and $|c_{d,i}\sin\delta_i|$, the two shifts in $\bar\theta_{\rm QCD}$ are comparable for $\chi_{\rm HC}\gg\chi_{\rm SI}$. At large $f$, where $\chi_{\rm SI}\gg\chi_{\rm HC}$, the shifts induced by $\Phi_1^d$ and $\Phi_2^d$ scale as $1/\chi_{\rm HC}$ and $1/\chi_{\rm SI}$, respectively. We therefore focus on the $a_1$ contribution. The resulting bands for $10^8\,\GeV\leq f_a\leq10^{16}\,\GeV$ are shown in Fig.~\ref{fig:quality-bands}. For $|c_{d,1}\sin\delta_1|=1$, the dashed contours mark the strong CP bound $|\Delta\bar\theta_{\rm QCD}^{(1)}|=10^{-10}$~\cite{Crewther:1979pi,Abel:2020NeutronEDM,Pospelov:2000ThetaEDM}.

At $f=10^6\,\GeV$, HC confinement sets $m_-$ in TS, whereas the suppressed small-instanton contribution leads to a much smaller $m_-$ in MFS, as discussed in Sec.~\ref{subsec:heavy-spectrum}. At $f=10^8\,\GeV$, HC confinement determines $m_-$ in both benchmarks, leading to comparable upper boundaries. Consequently, the MFS band spans a considerably wider mass range than the TS band.

The required operator dimension increases with $f_a$ at fixed $f$ and decreases with $m_-$ at fixed $f_a$. For example, at $f_a=10^9\,\GeV$, indicated by the vertical dash-dotted line, the QCD axion requires $d\geq9$. In both benchmarks, the bound can be relaxed to $d\geq7$ or $d\geq8$, depending on $m_-$. The additional curvature from HC confinement and small instantons thus alleviates the axion quality problem.

\subsection{Axion--photon couplings and constraints}
\label{subsec:axionphoton}

We assume that the PQ symmetries carry no additional electroweak anomalies. The gauge field along the $SU(N)$ generator in the second term of Eq.~\eqref{eq:hypercharge} mixes with the $U(1)_Y^\prime$ gauge field to form the SM hypercharge field. The $SU(N)$ component induces a direct photon coupling for $a_1$. \modelchange{Both axions also couple to photons through the anomalous HC singlet $\eta^\prime$, whose electromagnetic anomaly is determined by the electric charges of the light hyperfermions.}

Adapting the photon-coupling analysis in Ref.~\cite{Valenti:2022tsc} to our two-axion model, we integrate out the heavy $\eta^\prime$ to obtain
\begin{equation}
 {\cal L}_{\gamma\gamma}=\frac{\alpha}{8\pi}
 \left[\frac{k}{3N}\frac{a_1}{f_a}-k\frac{a_1+a_2}{f_a}\right]
 F_{\mu\nu}\widetilde F^{\mu\nu}~.
 \label{eq:photon-local}
\end{equation}
Here, the dimensionless anomalous singlet phase $\varphi_{\eta'}$~, normalized to enter the HC anomaly potential through $\bar\theta_{\rm HC}+\varphi_{\eta'}$~, satisfies $\varphi_{\eta'}\simeq-\bar\theta_{\rm HC}$ after the heavy $\eta'$ is integrated out. Its electromagnetic anomaly therefore generates the negative term proportional to $-k(a_1+a_2)/f_a$, opposite in sign to the direct $SU(N)$ contribution. In the mass basis of Eq.~\eqref{eq:ha-rotation}, this interaction takes the form
\begin{equation}
 {\cal L}=\sum_{i=\pm}\frac{g_i}{4}a_i F_{\mu\nu}\widetilde F^{\mu\nu}~,
\end{equation}
with couplings
\begin{equation}
 \begin{aligned}
 g_+&=\frac{\alpha}{2\pi f_a}\left[
 \left(\tfrac{k}{3N}-k\right)\cos\theta_{aa}-k\sin\theta_{aa}\right]~,
 \\
 g_-&=\frac{\alpha}{2\pi f_a}\left[
 -\left(\tfrac{k}{3N}-k\right)\sin\theta_{aa}-k\cos\theta_{aa}\right]~.
 \end{aligned}
 \label{eq:photon-eigenstates}
\end{equation}
The light-state coupling in Eq.~\eqref{eq:photon-eigenstates} vanishes at $\tan\theta_{aa}=3N/(3N-1)$, where the two contributions cancel. At large $N$, this angle lies just above $\pi/4$.

\begin{figure}[!tp]
 \centering
\newcommand{\boundpanel}[2]{%
   \hbox to \linewidth{\hfil\makebox[0pt][r]{\small(#1)\hspace{5pt}}%
     \raisebox{\dimexpr-\height+1.5ex\relax}{#2}\hfil}}
 \vbox{\offinterlineskip
   \boundpanel{a}{\includegraphics[width=0.605\linewidth]{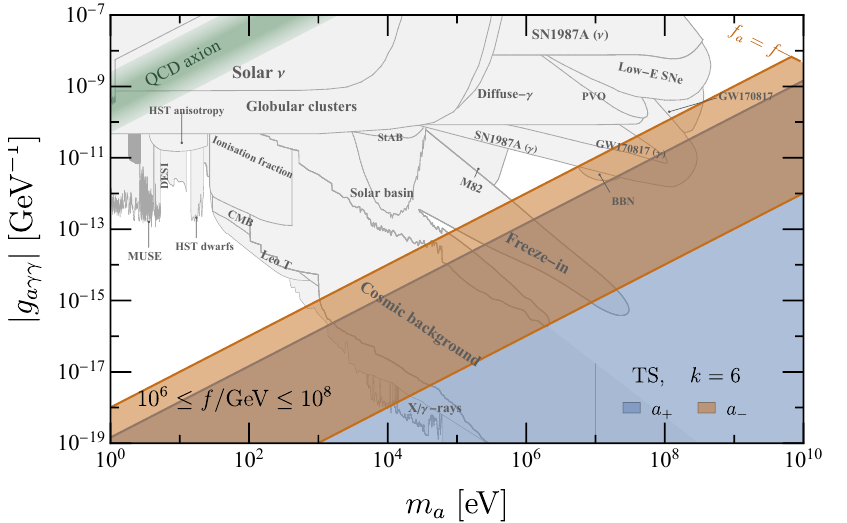}}\kern3pt
   \boundpanel{b}{\includegraphics[width=0.605\linewidth]{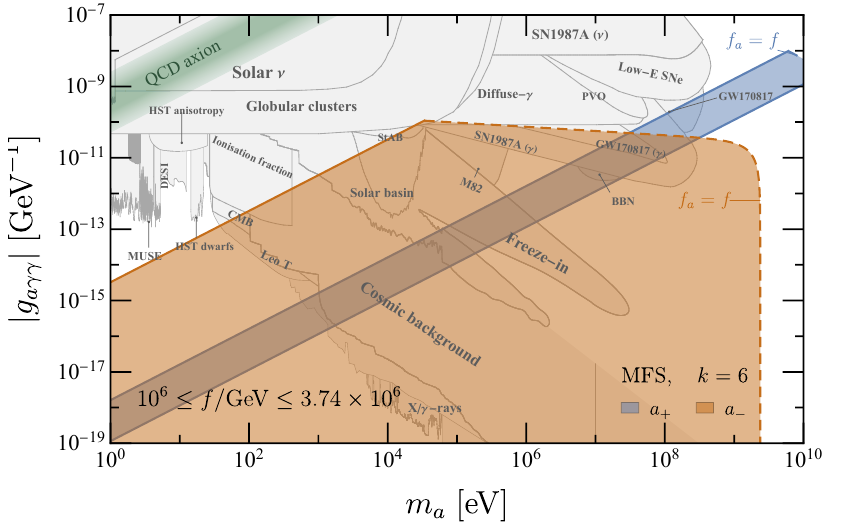}}\kern3pt
   \boundpanel{c}{\includegraphics[width=0.605\linewidth]{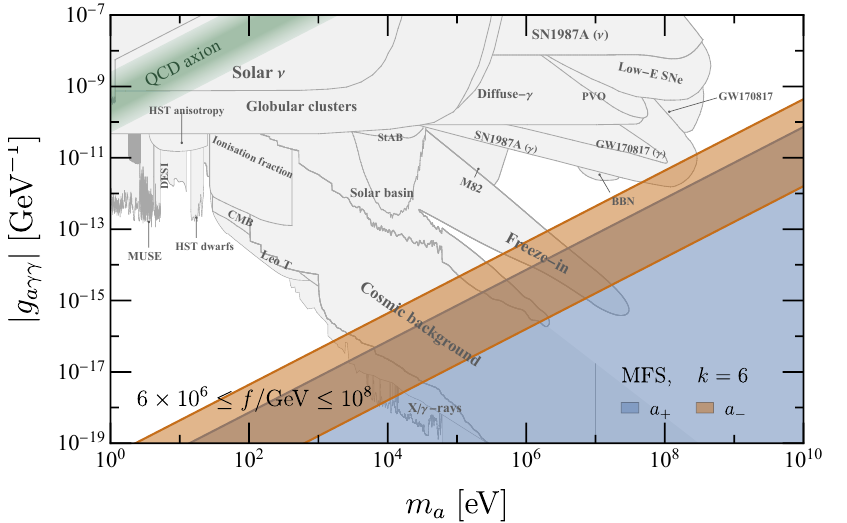}}}
 \caption{Axion--photon couplings as functions of the axion mass for $k=6$. Blue and orange denote the heavier and lighter eigenstates, respectively. The TS scan in panel~(a) covers $10^6\,\GeV\leq f\leq10^8\,\GeV$. The MFS scan in panel~(b) extends from $10^6\,\GeV$ to the light-state photon-coupling zero at $f\simeq3.74\times10^6\,\GeV$, while panel~(c) covers $6\times10^6\,\GeV\leq f\leq10^8\,\GeV$. The two bands correspond to the same scan over $(f,f_a)$, with each trajectory restricted to $f_a\geq f$. The axion constraints and the conventional QCD axion band in green are adapted from Ref.~\cite{AxionLimits}. The latter is extended into the displayed mass range, where it is excluded by existing constraints.
 }
 \label{fig:photon-bands}
\end{figure}

Figure~\ref{fig:photon-bands} presents the axion--photon couplings for both benchmarks with $k=6$, together with experimental limits and projected sensitivities \cite{AxionLimits}. The displayed limits and projected sensitivities retain the assumptions of their source analyses. For a given $f$, both $m_\pm$ and $|g_\pm|$ scale as $1/f_a$ and thus trace straight lines in the logarithmic mass--coupling plane. We then vary $f$ over the indicated ranges and restrict each trajectory to $f_a\geq f$. Accordingly, each band terminates at the cutoff of its own trajectories. The two bands remain correlated, as a given pair $(f,f_a)$ determines the masses and couplings of both eigenstates.

In both benchmarks, the axion parameter space extends beyond the conventional QCD axion relation, allowing both axions to be much heavier than the QCD axion at the same $f_a$. A substantial portion of the bands lies beyond the reach of existing experiments, motivating future axion searches. See Refs.\,\cite{Kelly:2020dda,Balkin:2021jdr, RebelloTeles:2023uig,FASER:2024bbl,Gao:2024rgl,Jiang:2024cqj,Jiang:2025nie,Wang:2025ncc,Chigusa:2025otr,Ai:2025cpj,Alimena:2026clk,bauer:2018uxu,zhang:2021sio,balkin:2023gya,Leys:2026daz} for examples of accelerator-based axion and axion-like particle (ALP) searches with different coupling structures.

For $m_a\lesssim10^6\,\mathrm{eV}$~, the bands overlap mainly with the cosmological and relic-decay constraints compiled in~\cite{AxionLimits}, including cosmic-background limits~\cite{PorrasBedmar:2024CosmicBackground}. In particular, the freeze-in bound uses the minimal relic abundance produced through the axion--photon coupling and constrains the resulting decay photons~\cite{Langhoff:2022bij}. Towards higher masses, SN1987A and GW170817 photon observations exclude portions of the bands with larger couplings~\cite{Muller:2023SNDecay,Diamond:2023cto}.

For the TS benchmark in panel~(a), the mixing angle remains nearly constant at $\theta_{aa}\simeq\pi/2$ over the scanned range of $f$, as shown in Fig.~\ref{fig:ha-top}. The small instanton susceptibility grows more rapidly with $f$ than the HC susceptibility (Fig.~\ref{fig:si-topsuppressed}). Consequently, the heavy axion mass is more sensitive to variations in $f$, leading to a broader band than that of the light axion. For $f\simeq10^6\,\GeV$~, the photon bounds from SN1987A and GW170817 exclude portions of the light-state band at $m_-\sim10^6\,\mathrm{eV}$ ($f_a\sim10^9\,\GeV$) and $m_-\sim10^7\text{--}10^8\,\mathrm{eV}$ ($f_a\sim10^8\,\GeV$)~, respectively. As $f$ increases, the photon coupling decreases at a fixed mass, and the light-state trajectories eventually leave the corresponding exclusion regions.

For the MFS benchmark, the cancellation in Eq.~\eqref{eq:photon-eigenstates} occurs at $f\simeq3.74\times10^6\,\GeV$, which defines the upper end of the scan in panel~(b). As shown in Fig.~\ref{fig:ha-multi}, this occurs just after $\theta_{aa}$ departs from the $\pi/4$ plateau. Near this point, $|g_-|$ tends to zero while $m_-$ remains finite at fixed $f_a$. The endpoints of the fixed-$f$ trajectories at $f_a=f$ consequently move towards vanishing photon coupling at finite mass. The cutoff therefore shapes the dip and limits the mass reach of the light-state band in this panel. Much of the low-$f$ band of the light state overlaps with the astrophysical and cosmological bounds. For the heavy one, in addition to the regime excluded by cosmic backgrounds and the freeze-in bounds, the SN1987A and GW170817 observations exclude portions around $m_+\sim10^7\,\mathrm{eV}$ ($f_a\sim10^9\,\GeV$) and $10^8\,\mathrm{eV}$ ($f_a\sim10^8\,\GeV$)~, respectively.

In panel~(c), we instead consider the large-$f$ regime, with $f\geq6\times10^6\,\GeV$, where small instantons dominate the heavy axion mass and HC confinement determines the light one. The bands therefore exhibit a more regular structure away from the cancellation case of $g_-$. Near the lower end of this scan, $f\simeq6\times10^6\,\GeV$~, the SN1987A photon-decay bound excludes part of the light-state band at $m_-\sim 10^8\,\mathrm{eV}$ ($f_a\sim10^9\,\GeV$)~. As $f$ grows, this exclusion weakens and is absent at $f\sim10^8\,\GeV$.

\subsection{Goldstones at colliders}\label{subsec:collider}

The electroweak doublets, triplets and charged singlets acquire masses of order $f$ from gauge loops (Sec.~\ref{subsec:conf-goldstones}). For $f\gtrsim10^4\,\GeV$, these states are beyond the reach of the Large Hadron Collider (LHC). We therefore consider the 13 electroweak-neutral singlets $s_a$.

The Higgs mixing in Eq.~\eqref{eq:doubletpotential} depends on the singlets through the coefficients $\mu_{HC,A}^2(s)$. We integrate out the composite doublets of approximately common mass $m_{H_C}$ as in Sec.~\ref{sec:higgsmixing}. The singlet-dependent part of the matched potential follows from Eqs.~\eqref{eq:Hthreshold} and~\eqref{eq:flavortuning},
\begin{equation}
 V_{\rm match}\supset-2C_{\rm mix}f^2
 \operatorname{Re}\operatorname{Tr}(\lambda_u R\lambda_d^T L)\,H^\dagger H~.
 \label{eq:collider-matching}
\end{equation}
Because this portal is proportional to the neutral-singlet potential in Eq.~\eqref{eq:pNGB_neutral_yukawa_potential}, its linear term vanishes at the same vacuum and its quadratic term is diagonal in the singlet mass basis,
\begin{equation}
 V_{\rm portal}=\frac12\sum_{a=1}^{13}\kappa_a s_a^2H^\dagger H~,
 \qquad
 \kappa_a=\frac{NC_{\rm mix}}{|c_{ud}|}\frac{m_{s_a}^2}{f^2}~.
 \label{eq:collider-portal}
\end{equation}
For $f=10^6\,\GeV$, $k=6$ ($N=15$), $C_{\rm mix}=1$ and $c_{ud}=-1$, the lightest TS singlet has a mass of about $75\,\GeV$ (Fig.~\ref{fig:pNGBspectrum_allbenchmark}). Higgs decay into a singlet pair is therefore kinematically closed. Even off shell, the Higgs couples weakly to the lightest pair, with $\kappa_1=\mathcal O(10^{-7})$, and heavier pairs require larger invariant masses. In MFS, by contrast, the singlet masses range from about $0.14$ to $20\,\GeV$, so all 13 channels contribute to the on-shell width,
\begin{equation}
 \Gamma_{ss}=\frac{N^2C_{\rm mix}^2v_{\rm EW}^2}
 {32\pi m_h|c_{ud}|^2f^4}\sum_{a=1}^{13}m_{s_a}^4
 \sqrt{1-\frac{4m_{s_a}^2}{m_h^2}}~.
 \label{eq:collider-totalwidth}
\end{equation}
At this point $\Gamma_{ss}\sim\mathcal O(10^{-15})\,\GeV$ and $\operatorname{BR}(h\to ss)\sim\mathcal O(10^{-13})$. For comparison, the ATLAS limit on invisible decays is $\operatorname{BR}(h\to\mathrm{inv})<0.107$ at $95\%$ confidence level~\cite{ATLAS:2023InvisibleCombination}, which lies far above that in our model.

The kinetic terms of the composite doublets also induce a derivative interaction,
\begin{equation}
 {\cal L}_{\partial sH}=\sum_{a=1}^{13}\frac{c_H^{(a)}}{f}
 (\partial_\mu s_a)H^\dagger i\overleftrightarrow{D}^{\mu}H~.
 \label{eq:collider-derivative}
\end{equation}
In the flavor-aligned limit, the coefficient is
\[
 c_H^{(a)}\simeq-\frac{C_{\rm mix}f^2}{m_{H_C}^2}
 \sum_{i=1}^3 w_i^{(a)}(u_i^2-d_i^2)~,
\]
where $u_i,d_i$ are the HC Yukawas in Table~\ref{tab:conf-pngb-spectrum} and $w_i^{(a)}$ is the projection of $s_a$ onto flavor $i$.
The corresponding interaction with SM quarks is
\begin{equation}
 {\cal L}_{sqq}=-i\sum_{a,q}c_{qqs_a}s_a\bar q\gamma_5q~.
 \label{eq:collider-quark}
\end{equation}
Its coefficient has magnitude $|c_{qqs_a}|=|c_H^{(a)}|m_q/f$.

For $m_{H_C}\simeq2f$ and flavor projections of order unity, the third generation dominates the TS sum, with $|c_H^{(a)}|\lesssim\mathcal O(10^{-4})$. In MFS the HC Yukawas are of order $10^{-5}$ and $|c_H^{(a)}|\lesssim\mathcal O(10^{-10})$. The largest quark coupling is to the top. At $f=10^6\,\GeV$ it reaches at most $\mathcal O(10^{-8})$ in TS and $\mathcal O(10^{-13})$ in MFS, so singlet radiation from quarks is negligible. Electroweak loops further suppress flavor-changing channels, while heavy enlarged-color gauge boson exchange is suppressed by $v_\Sigma$.

For fixed Yukawas and matching coefficients, $\kappa_a$ is independent of $f$ and $N$. As $f$ increases, however, Higgs decay channels close successively and the singlet--quark couplings fall as $1/f$. Higgs-mediated and quark-induced production thus place negligible collider constraints on either benchmark at high $f$.

\section{Radiative corrections to axion alignment} \label{sec:loopcorrections}

Radiative corrections can shift the minima of the three axion potentials in Eq.~\eqref{eq:alignedpotential}. We define the correction to the phase relation in Eq.~\eqref{eq:phasealignment} as
\begin{equation}
 \delta\theta=\delta\bar\theta_{\rm HC}-\delta\bar\theta_{\rm QCD}-\delta\bar\theta_{\rm SI}~,~\label{eq:loop-relativeangle}
\end{equation}
which is subject to the strong CP bound $|\delta\theta|\lesssim10^{-10}$. In the following, we examine the contributions from Yukawa RG running and heavy fermion threshold corrections.

\subsection{Yukawa running below the heavy thresholds}
\label{subsec:loop-invariants}

Below the heavy-fermion thresholds, we compute Yukawa running from the Higgs interactions of the quarks and light hyperfermions. We therefore use the flavor symmetries of these light fields to organize the corrections. Since $\delta\theta$ is flavor invariant and CP odd, we construct Yukawa invariants with these properties to estimate its magnitude and the lowest possible loop order~\cite{EllisGaillard1979,KhriplovichVainshtein1994}.

In the absence of the Higgs Yukawa couplings, the quarks and the light hyperfermions have independent non-Abelian flavor symmetries,
\[
 G_{\rm QCD}=SU(3)_{q_L}\times SU(3)_u\times SU(3)_d~,\qquad
 G_{\rm HC}=SU(3)_{Q_L}\times SU(3)_{\chi_u}\times SU(3)_{\chi_d}~.
\]
For $r=u,d$, the Yukawa matrices transform as $Y_r\to U_{q_L}^*Y_rU_r^\dagger$ and $\lambda_r\to U_{Q_L}^*\lambda_rU_{\chi_r}^\dagger$ in the left-handed Weyl convention of Sec.~\ref{sec:model}. To construct flavor invariants from these Yukawa couplings, we contract the singlet flavor indices between each Yukawa matrix and its Hermitian conjugate to define the Hermitian bilinears
\begin{equation}
 A=Y_uY_u^\dagger~,\quad B=Y_dY_d^\dagger~,\qquad
 A_K=\lambda_u\lambda_u^\dagger~,\quad B_K=\lambda_d\lambda_d^\dagger~,
 \label{eq:loop-flavorspurions}
\end{equation}
where $(A,B)$ and $(A_K,B_K)$ act on the flavor spaces of the SM and HC doublets, respectively. Traces of products of these bilinears within each sector are flavor invariant. The flavor traces are thus taken separately in the two spaces. For a Yukawa matrix $Y_a\in\{Y_u,Y_d,\lambda_u,\lambda_d\}$, the first-order change in its determinant phase is
\begin{equation}
 \delta\arg\det Y_a=\operatorname{Im}\operatorname{Tr}(Y_a^{-1}\delta Y_a)~.
 \label{eq:loop-detphase}
\end{equation}
Since $\delta Y_a$ and $Y_a$ transform identically under the flavor symmetry, the perturbative Yukawa products in $\delta Y_a$ consist of an overall $Y_a$ and an even number of Yukawa matrices with the flavor indices contracted. The overall $Y_a$ cancels against $Y_a^{-1}$ in Eq.~\eqref{eq:loop-detphase}, and the determinant phase is thus governed by traces of Yukawa bilinears. Only CP-odd Yukawa products contribute to the imaginary part in Eq.~\eqref{eq:loop-detphase} and can therefore induce a shift in the corresponding vacuum angle~\cite{EllisGaillard1979,KhriplovichVainshtein1994}. The leading CP-odd Yukawa products in the two sectors take the Jarlskog form~\cite{Jarlskog:1985Invariant},
\begin{equation}
 I_{12}^{\rm QCD}=\operatorname{Im}\operatorname{Tr}(A^2B^2AB)~,\qquad
 I_{12}^{\rm HC}=\operatorname{Im}\operatorname{Tr}(A_K^2B_K^2A_KB_K)~.
 \label{eq:loop-I12}
\end{equation}
Each pair of Yukawa vertices in the RG corrections introduces a loop factor. The twelve Yukawa factors in Eq.~\eqref{eq:loop-I12} therefore require at least six loops, although diagrammatic cancellations can postpone the first nonzero contribution. We use the corresponding power-counting estimate
\begin{equation}
 \delta\theta\sim\frac{I_{12}}{(4\pi)^{12}}\ll 10^{-10}~.
 \label{eq:loop-nda}
\end{equation}
The six-loop factor alone is $(4\pi)^{-12}\simeq6\times10^{-14}$, already below the strong CP bound even before including the Yukawa suppression.

\subsection{Heavy fermion threshold corrections}
\label{subsec:loop-radial}

\modelchange{As shown in Sec.~\ref{sec:phases}, the block-triangular structure of the fermion mass matrices ensures that $Y_{\Sigma u}$ and $Y_{\Sigma d}$ do not enter the HC vacuum angle at tree level. Nevertheless, the heavy singlets inherit Higgs Yukawa couplings through their admixtures of $U_R^c$ and $D_R^c$. Integrating them out can therefore induce finite threshold corrections to the light Yukawa matrices.} \modelchange{These corrections generally involve both heavy and light fermion propagators and can be expanded in powers of the light-to-heavy fermion mass ratios.} From linear order onwards, additional Yukawa factors may enter through the light fermion propagators at a fixed loop order. The Yukawa power counting therefore no longer follows directly from the loop order. \modelchange{However, these terms are suppressed by powers of the small ratios $v_{\rm EW}/M_{S_r,i}$.}

The zeroth-order finite contribution is not subject to this suppression and can induce a shift in $\theta$ if it contains a CP-odd Yukawa product. Its Yukawa factors originate from the interaction vertices, and each loop introduces at most two additional Yukawa factors. We therefore focus on the leading CP-odd Yukawa products contributing to this term.

\modelchange{At $\langle H\rangle=0$, the heavy singlets $\chi_u^H$ and $\chi_d^H$ in Eq.~\eqref{eq: heavyhcfermion} are orthogonal to the light states $\chi_u$ and $\chi_d$, respectively. For three generations, the original fields are related to the mass eigenstates by}
\begin{equation}
 \begin{pmatrix}U_R^c\\ \psi'_U\end{pmatrix}
 =\begin{pmatrix}S_u&C_u\\ T_u&R_u\end{pmatrix}
 \begin{pmatrix}\chi_u\\ \chi_u^H\end{pmatrix}~,\qquad
 \begin{pmatrix}D_R^c\\ \psi'_D\end{pmatrix}
 =\begin{pmatrix}S_d&C_d\\ T_d&R_d\end{pmatrix}
 \begin{pmatrix}\chi_d\\ \chi_d^H\end{pmatrix}~,
 \label{eq: tcrotat}
\end{equation}
where $S_r$, $C_r$, $T_r$ and $R_r$ are the $3\times3$ flavor blocks of the $6\times6$ unitary rotation in each sector $r=u,d$. Only the first block row of each rotation enters the Higgs interactions. The light singlets have the Yukawa couplings $\lambda_r=Y_rS_r$ of Eq.~\eqref{eq:flavormatching}, while the heavy singlets have $\lambda_r^H=Y_rC_r$.

The light and heavy Yukawa matrices transform as $\lambda_r\to U_{Q_L}^*\lambda_r U_{\chi_r}^\dagger$ and $\lambda_r^H\to U_{Q_L}^*\lambda_r^H U_{\chi_r^H}^\dagger$, respectively, where $U_{\chi_r^H}\in SU(3)_{\chi_r^H}$ is the flavor rotation of the three heavy HC singlets $\chi_r^H$. \modelchange{At $\langle H\rangle=0$, $Q_L$ is the only HC fermion doublet in each generation. Each HC Yukawa vertex involving the Higgs therefore couples a light doublet to either a light or a heavy singlet.}

The heavy Yukawa bilinears are $A_H=\lambda_u^H\lambda_u^{H\dagger}$ and $B_H=\lambda_d^H\lambda_d^{H\dagger}$. Contracting the singlet flavor indices leaves only the flavor rotation of $Q_L$. Both the light and heavy bilinears then transform as
\[
 A_{K,H}\to U_{Q_L}^*A_{K,H}U_{Q_L}^T~,\qquad
 B_{K,H}\to U_{Q_L}^*B_{K,H}U_{Q_L}^T~,
 \qquad U_{Q_L}\in SU(3)_{Q_L}~.
\]
The leading CP-odd flavor invariants constructed from these four bilinears are
\begin{equation}
  \begin{aligned}
 &\operatorname{Im}\operatorname{Tr}(A_KB_KA_H)~,\qquad
 \operatorname{Im}\operatorname{Tr}(A_KB_KB_H)~,\\
 &\operatorname{Im}\operatorname{Tr}(A_HB_HA_K)~,\qquad
 \operatorname{Im}\operatorname{Tr}(A_HB_HB_K)~.
  \end{aligned}  
\end{equation}
To evaluate these invariants, we use the unitarity relation $S_rS_r^\dagger+C_rC_r^\dagger=\mathbf 1_3$ from Eq.~\eqref{eq: tcrotat}, which implies
\begin{equation}
 A_H=A-A_K~,\qquad B_H=B-B_K~,
 \label{eq:loop-heavybilinears}
\end{equation}
The four HC flavor invariants can thus be expressed as linear combinations of the following Yukawa products,
\begin{equation}
 \begin{aligned}
 I_{6,1}&=\operatorname{Im}\operatorname{Tr}(ABA_K)~,&
 I_{6,2}&=\operatorname{Im}\operatorname{Tr}(ABB_K)~,\\
 I_{6,3}&=\operatorname{Im}\operatorname{Tr}(AA_KB_K)~,&
 I_{6,4}&=\operatorname{Im}\operatorname{Tr}(BA_KB_K)~.
 \end{aligned}
 \label{eq:loop-I6}
\end{equation}
According to the perturbative power counting discussed above, these products can first contribute to the finite threshold corrections at three loops. Among them, $I_{6,2}$ and $I_{6,4}$ are suppressed by $y_t^2y_b^4$. For $I_{6,1}$ and $I_{6,3}$, we work in the basis where $Y_u$ is diagonal. Since $B$, $A_K$ and $B_K$ are Hermitian, the diagonal elements of $A_K$ contribute only to the real parts of the traces. The unitarity of the fermion mixing matrix requires $|(A_K)_{ij}|\leq y_i y_j$. Consequently, the largest off-diagonal elements of $A_K$ are at most of order $y_ty_c$, while the elements of $B$ and $B_K$ are bounded by $y_b^2$. We then estimate the corresponding three-loop corrections as
\begin{equation}
 |\delta\theta|\sim\frac{|I_6|}{(4\pi)^6}
 \lesssim\frac{y_t^3y_b^2y_c}{(4\pi)^6}
 \sim\mathcal O(10^{-12})~.
 \label{eq:loop-thresholdnda}
\end{equation}
This estimate lies below the strong CP bound for general flavor structures of $S_u$ and $S_d$, even with order-one flavor-mixing and CP-phase factors. Smaller mixing angles or CP-violating phases would further suppress the correction, making the estimate very conservative.

\section{Conclusions}\label{sec:conclusions}

Raising the confinement scale to enhance the axion mass generically increases Higgs fine-tuning in enlarged-color models with Higgs-coupled quark partners. We have presented a fermion-mixing mechanism that weakens this correlation. Mixing the iso-singlet partners with additional fermions suppresses their Higgs Yukawa couplings while preserving the SM quark Yukawas. The Higgs mass correction is dominated by the largest partner Yukawas, whereas the HC axion potential is controlled by the smallest up- and down-type Yukawa products. Suppressing the larger couplings therefore reduces the Higgs mass correction with little change in the axion potential. At fixed confinement-induced axion mass, our benchmark reduces the Higgs mixing tuning by up to $10^8$ compared with the unsuppressed enlarged-color model.

\modelchange{The gauge symmetries and fermion content restrict the renormalizable interactions so that singlet mixing introduces no relative phase among the QCD, HC and $Sp(2k)$ small-instanton potentials at tree level.} HC inherits the sum of the two ultraviolet vacuum angles and axion couplings. Quark Yukawa phases shift the QCD and HC angles equally, while heavy-fermion mass phases shift the small-instanton and HC angles equally. The two axions can therefore minimize all three potentials at the same CP-conserving vacuum. HC confinement lifts one axion combination, while the independent $Sp(2k)$ small-instanton potential lifts the remaining flat direction. Both states can thus be heavier than the conventional QCD axion while preserving the strong CP solution. The same dynamics also alleviate the axion quality problem by reducing the sensitivity of $\bar\theta_{\rm QCD}$ to Planck-suppressed PQ-breaking operators.

Radiative corrections from the allowed interactions can still shift the relative phases of the three potentials. For Yukawa running, the relevant CP-odd flavor invariants contain twelve Yukawa factors, so misalignment can arise only at six loops or higher. Heavy-fermion thresholds can contribute at three loops, but the quark Yukawa hierarchy further suppresses their effect. The conservative power-counting estimate of $|\delta\theta|\lesssim\mathcal O(10^{-12})$ lies below the strong CP bound of $10^{-10}$.

The two axion mass eigenstates have correlated masses and photon couplings determined by their mixing. Their mass--coupling bands extend beyond the conventional QCD axion relation and provide targets for future searches. Destructive interference can strongly suppress the lighter state's photon coupling even when its mass remains finite, reducing the sensitivity of photon-based searches in this region. The HC sector also contains light neutral pNGBs, while the electroweak-charged states lie beyond LHC reach for $f\gtrsim10^4\,\GeV$. Although the neutral states can be light enough to appear in Higgs decays, their suppressed Higgs-portal and quark couplings make collider production negligible in our benchmarks. Their cosmological evolution, together with that of the two axions, and their possible contribution to dark matter remain for future investigation.

\acknowledgments

V.d.R. acknowledges support from National Natural Science Foundation (grant No.~12547104 and grant No.~12347103). X.J. and D.L. were supported by the National Natural Science Foundation of China under Grant No.~12547104. T.M. acknowledges partial support from the Chinese Academy of Sciences Pioneer Initiative ``Talent Introduction Plan'' (grant No.~E4ER6601A2), the Fundamental Research Funds for the Central Universities (grant No.~E4EQ6602X2), and the National Natural Science Foundation of China (grant No.~E514660101).

\appendix
\section*{Appendix}
\section{Higgs-induced chiral potential}
\label{app:higgs_induced_potential}\label{app:Y}

This appendix constructs the Higgs-induced pNGB potential and restricts it to the electroweak-singlet condensates relevant for the axion potential. We distinguish elementary--composite Higgs mixing from the vacuum-energy contribution generated by an internal Higgs propagator.

The light hyperfermions couple to the Higgs through the Yukawa interactions in Eq.~\eqref{eq:lightL} of Sec.~\ref{sec: lighttcf}. We resolve the Higgs doublet into four real fields, $H=(h_1+i h_2,h_3+i h_4)^T/\sqrt{2}$. The coefficient of each real component $h_\alpha$ in the hyperfermion bilinear is an antisymmetric Yukawa spurion $Y_\chi^\alpha$. At first order in these spurions the chiral potential has the form
\begin{equation}
 V_Y^{(1)}\propto f^3\sum_{\alpha=1}^{4} h_\alpha\,
 \operatorname{Re}\operatorname{Tr}(Y_\chi^\alpha\Pi)~.
\end{equation}
Even before electroweak symmetry breaking, this term mixes the elementary Higgs with the composite doublets discussed in Sec.~\ref{sec:higgsmixing}. The trace starts at first order in composite-doublet fluctuations and vanishes for an electroweak-singlet condensate, since the bilinears $Q_L\chi_{u,d}$ transform as doublets. Thus, the linear term does not by itself generate a potential for the singlet orientations at $\langle H\rangle=0$. For a Yukawa coupling $\lambda_r$, the Higgs vacuum value enters the potential directly at order $\lambda_r v_{\rm EW} f^3$, with a suppression of $v_{\rm EW}/f$ relative to the natural $f^4$ scale. After the composite doublets relax to their induced vacuum values, the correction to the neutral potential is of order $v_{\rm EW}^2 f^2$ with two Yukawa insertions.

At second order the chiral potential contains three independent invariants. With their respective matching coefficients left implicit, these read
\begin{equation}
 \begin{aligned}
 &f^2 \sum_{\alpha,\beta=1}^{4} h_\alpha h_\beta\,
   \operatorname{Re}\operatorname{Tr}(Y_\chi^\alpha\Pi Y_\chi^\beta\Pi)~,\\
 &f^2 \sum_{\alpha,\beta=1}^{4} h_\alpha h_\beta\,
   \operatorname{Re}\!\left[\operatorname{Tr}(Y_\chi^\alpha\Pi)
                \operatorname{Tr}(Y_\chi^\beta\Pi)^*\right]~,\\
 &f^2 \sum_{\alpha,\beta=1}^{4} h_\alpha h_\beta\,
   \operatorname{Re}\!\left[\operatorname{Tr}(Y_\chi^\alpha\Pi)
                \operatorname{Tr}(Y_\chi^\beta\Pi)\right]~.
 \end{aligned}
 \label{eq:appendixspurion}
\end{equation}
The expressions above still contain two Higgs fields. A Higgs-independent contribution to the vacuum energy arises when the Higgs fields at the two Yukawa vertices are connected by an internal propagator. Since this contribution is present even at $\langle H\rangle=0$, it does not require the Higgs VEV or the induced composite-doublet VEVs. In doublet notation the propagators satisfy
\begin{equation}
 \langle H_a H_b\rangle=0~,\qquad
 \langle\widetilde H_a\widetilde H_b\rangle=0~,\qquad
 \langle H_a\widetilde H_b\rangle=\varepsilon_{ba}\Delta~,
\end{equation}
where $\varepsilon_{12}=+1$ and $\Delta$ is the scalar propagator.

To derive the axion potential, we restrict the chiral potential to the electroweak-singlet pNGB sector. On this subspace, $\operatorname{Tr}(Y_\chi^\alpha\Pi)=0$, so the second and third invariants in Eq.~\eqref{eq:appendixspurion} do not contribute. We therefore focus on the first, single-trace invariant. In the holomorphic single trace the first two propagators eliminate pairs of up-type vertices and pairs of down-type vertices, respectively. The remaining contraction thus pairs one $\lambda_u$ with one $\lambda_d$ and gives the first term of Eq.~\eqref{eq:conf-chargedpotential},
\begin{equation}
 V_{ud}=-\frac{c_{ud}f^4}{4N}\sum_{\alpha=1}^{4}
 \operatorname{Re}\operatorname{Tr}(Y_\chi^\alpha\Pi Y_\chi^\alpha\Pi)~.
 \label{eq:app-ud}
\end{equation}
The coefficient $c_{ud}$ includes the Higgs propagator integral and the nonperturbative HC matching. The contraction identifies the surviving Yukawa structures, while their overall strength remains a matching parameter. In the basis $\chi=(Q_L^u,Q_L^d,\chi_u,\chi_d)^T$, the four spurions are
\begin{align}
 Y_\chi^1
 &=\frac{1}{\sqrt{2}}
 \begin{pmatrix}
 0 & 0 & 0 & -\lambda_d\\
 0 & 0 & -\lambda_u & 0\\
 0 & \lambda_u^T & 0 & 0\\
 \lambda_d^T & 0 & 0 & 0
 \end{pmatrix}~,
 \qquad
 Y_\chi^2
 =\frac{i}{\sqrt{2}}
 \begin{pmatrix}
 0 & 0 & 0 & \lambda_d\\
 0 & 0 & -\lambda_u & 0\\
 0 & \lambda_u^T & 0 & 0\\
 -\lambda_d^T & 0 & 0 & 0
 \end{pmatrix}~,
 \\[6pt]
 Y_\chi^3
 &=\frac{1}{\sqrt{2}}
 \begin{pmatrix}
 0 & 0 & \lambda_u & 0\\
 0 & 0 & 0 & -\lambda_d\\
 -\lambda_u^T & 0 & 0 & 0\\
 0 & \lambda_d^T & 0 & 0
 \end{pmatrix}~,
 \qquad
 Y_\chi^4
 =\frac{i}{\sqrt{2}}
 \begin{pmatrix}
 0 & 0 & \lambda_u & 0\\
 0 & 0 & 0 & \lambda_d\\
 -\lambda_u^T & 0 & 0 & 0\\
 0 & -\lambda_d^T & 0 & 0
 \end{pmatrix}~.
\end{align}
Here each entry is a $3\times3$ flavor block.

The Yukawa contribution to the pNGB masses follows from the expansion of Eq.~\eqref{eq:conf-chargedpotential} in fluctuations about the vacuum. To determine the vacuum alignment in an axion background, we can restrict the condensate to the electroweak-singlet sector. The electroweak gauge interactions preserve $SU(3)_{Q_L}\times SU(3)_{\chi_u}\times SU(3)_{\chi_d}\times U(1)_B$. The doublet condensate is antisymmetric in weak isospin and symmetric in flavor, so it breaks $SU(3)_{Q_L}$ to $SO(3)_{Q_L}$. The condensate of up- and down-type singlets breaks $SU(3)_{\chi_u}\times SU(3)_{\chi_d}$ to the diagonal $SU(3)_V$. These two cosets account for five and eight singlet directions, respectively. The gauge boson $X_\mu$ absorbs the remaining baryon direction of the fourteen electroweak singlets.

The pNGBs associated with the condensate formed by doublet hyperfermions are parameterized by $L\in SU(3)_{Q_L}/SO(3)_{Q_L}$. Those associated with the $\chi_u\chi_d$ condensate are parameterized by $R\in[SU(3)_{\chi_u}\times SU(3)_{\chi_d}]/SU(3)_V$. The corresponding fermion condensates satisfy
\[
 \langle Q_{L,i}^u Q_{L,j}^d\rangle\propto L_{ij}~,
 \qquad
 \langle\chi_{u,i}\chi_{d,j}\rangle\propto R_{ij}~,
\]
where Lorentz and HC indices are contracted and the common condensate magnitude is factored out. Both fermion bilinears are electroweak singlets. Combining these two condensates gives the singlet configuration of the full matrix $\Pi$,
\begin{equation}
 \Pi(L,R)=\begin{pmatrix}
 0&L&0&0\\-L&0&0&0\\0&0&0&R\\0&0&-R^T&0
 \end{pmatrix}~,
 \label{eq:conf-neutral-orientation}
\end{equation}
where $L=L^T$, $L^\dagger L=R^\dagger R=\mathbf{1}_3$ and $\det L=\det R=1$. We choose $\Pi_0=\Pi(\mathbf{1}_3,\mathbf{1}_3)$ as the reference vacuum. This block structure makes $\operatorname{Tr}(Y_\chi^\alpha\Pi)=0$ explicit, confirming the absence of the double-trace terms on the singlet subspace. For the surviving single-trace term in Eq.~\eqref{eq:app-ud}, direct substitution of the four spurions and the neutral condensate gives
\begin{equation}
 \sum_{\alpha=1}^{4}\operatorname{Tr}(Y_\chi^\alpha\Pi Y_\chi^\alpha\Pi)
 =-8\operatorname{Tr}(\lambda_u R\lambda_d^T L)~.
 \label{eq:app-neutral-trace}
\end{equation}
The Yukawa potential on the singlet subspace is therefore
\begin{equation}
 V_Y^{\rm neutral}=\frac{2c_{ud}f^4}{N}\operatorname{Re}\operatorname{Tr}
 \left(\lambda_u R\lambda_d^T L\right)~.
 \label{eq:pNGB_neutral_yukawa_potential}
\end{equation}

In an axion background, the Yukawa couplings carry the HC vacuum angle. Appendix~\ref{app:dashenalignment} minimizes this potential over $L$ and $R$ to obtain the axion potential.

\section{Dashen alignment and axion potential}
\label{app:dashenalignment}
We obtain the HC axion potential by minimizing Eq.~\eqref{eq:pNGB_neutral_yukawa_potential} over the singlet pNGBs at fixed $\bar\theta_{\rm HC}$~\cite{Dashen:1970et,Sannino:2026wgx}. Its curvature near the CP-conserving minimum determines $\chi_{\rm HC}$. To simplify the analytic minimization, we take the axion-independent Yukawa matrices to be real and diagonal in a common flavor basis. This approximation is used to derive the generation-by-generation susceptibility formula, but it is not required for the tree-level phase alignment established in Sec.~\ref{sec:phases}. We determine the vacuum alignment for small $\bar\theta_{\rm HC}$ near $L=R=\mathbf{1}_3$, writing
\begin{equation}
L=\operatorname{diag}
\left(e^{i\varphi_{L,1}},
e^{i\varphi_{L,2}},
e^{i\varphi_{L,3}}\right)~,
\qquad
R=\operatorname{diag}
\left(e^{i\varphi_{R,1}},
e^{i\varphi_{R,2}},
e^{i\varphi_{R,3}}\right)~.
\label{eq:app-dashenphases}
\end{equation}
The conditions $\det L=\det R=1$ impose
\begin{equation}
\sum_{i=1}^{3}\varphi_{L,i}=0~,
\qquad
\sum_{i=1}^{3}\varphi_{R,i}=0~,
\label{eq:conf-dashenconstraints}
\end{equation}
so that four of the six vacuum phases are independent.

A chiral rotation transfers the HC vacuum angle to the Yukawa couplings, as discussed in Sec.~\ref{subsec:conf-susceptibility}. We distribute this phase equally among the three generation terms. In the phase convention used below, each term therefore contains $\bar\theta_{\rm HC}/3$, and the potential takes the form
\begin{equation}
V_{\rm HC}
=-\frac{2|c_{ud}|}{N}f^4
\sum_{i=1}^{3}p_i
\cos\left(
\frac{\bar\theta_{\rm HC}}{3}
+\varphi_{L,i}+\varphi_{R,i}
\right)~,
\label{eq: Vpotential_y_Dashen}
\end{equation}
where $c_{ud}<0$ and $p_i=u_i d_i>0$ are the generation-dependent Yukawa products defined in Sec.~\ref{subsec:conf-goldstones}.

We now vary the condensate phases at fixed $\bar\theta_{\rm HC}$, imposing both determinant constraints with Lagrange multipliers. The phase derivatives are proportional to $p_i\sin(\bar\theta_{\rm HC}/3+\varphi_{L,i}+\varphi_{R,i})$. Stationarity requires these quantities to be equal across generations, giving the Dashen equations
\begin{equation}
\begin{aligned}
    p_1\sin\left(
    \frac{\bar{\theta}_{\rm HC}}{3}
    +\varphi_{L,1}+\varphi_{R,1}
    \right)
    &=
    p_2\sin\left(
    \frac{\bar{\theta}_{\rm HC}}{3}
    +\varphi_{L,2}+\varphi_{R,2}
    \right)
    \\ &=
    p_3\sin\left(
    \frac{\bar{\theta}_{\rm HC}}{3}
    +\varphi_{L,3}+\varphi_{R,3}
    \right)~.
\end{aligned}
\end{equation}
The constraints fix the sum of the three cosine arguments to $\bar\theta_{\rm HC}$. Near $\bar\theta_{\rm HC}=0$, linearizing the sines therefore gives
\begin{equation}
    \varphi_{L,i}+\varphi_{R,i}
    =
    \left[
    \frac{1}{p_i\sum_{j=1}^{3}p_j^{-1}}
    -\frac{1}{3}
    \right]\bar{\theta}_{\rm HC}
    +\mathcal{O}(\bar{\theta}_{\rm HC}^{3})~.
\end{equation}

Only $\varphi_{L,i}+\varphi_{R,i}$ is fixed for each generation. The remaining freedom to separate the two phases does not affect the minimum energy, since the potential depends only on their sum. Substituting this solution into the potential and expanding to quadratic order gives
\begin{equation}
\begin{aligned}
 V_{\rm HC}^{\min}(\bar\theta_{\rm HC})
 &=V_{\rm HC}^{\min}(0)
 +\frac{|c_{ud}|f^4}{N}
 \left(\sum_{i=1}^3 p_i^{-1}\right)^{-1}
 \bar\theta_{\rm HC}^{\,2}
 +\mathcal O(\bar\theta_{\rm HC}^{\,4})\\
 &=V_{\rm HC}^{\min}(0)
 +\frac12\chi_{\rm HC}\bar\theta_{\rm HC}^{\,2}
 +\mathcal O(\bar\theta_{\rm HC}^{\,4})~.
\end{aligned}
\label{eq:app-dashen-curvature}
\end{equation}
The curvature thus reproduces the susceptibility in Eq.~\eqref{eq: chi_tc}, with $p_i=u_i d_i$.

\bibliographystyle{JHEP}
\bibliography{PhenoRef}
\end{document}